\pdfoutput=1
\documentclass[aps,twocolumn,preprintnumbers,prd,nofootinbib,10pt]{revtex4-2}

\usepackage{aas_macros}
\usepackage{graphicx}
\usepackage{amsmath,amssymb,amsfonts}
\usepackage{xcolor}
\usepackage{array}
\usepackage[english]{babel}
\usepackage{bm}
\usepackage[T1]{fontenc}
\usepackage{hyperref}
\hypersetup{colorlinks=true, linktoc=all, linkcolor=red, citecolor=blue, urlcolor=blue}
\usepackage[normalem]{ulem}

\newcommand{\ii}{\mathrm{i}}
\newcommand{\dd}{\mathrm{d}}
\newcommand{\beq}{\begin{equation}}
\newcommand{\eeq}{\end{equation}}

\begin{document}
\preprint{LIGO-P2600657}
\preprint{VIR-0957A-26}

\title{Resolving the fold pair: matched filtering of gravitational waves lensed near caustics}

\author{Anna Moreso Serra}
\email{amoreso@icc.ub.edu}
\author{Oleg Bulashenko}
\email{oleg@fqa.ub.edu}
\affiliation{Institut de Ci\`encies del Cosmos (ICCUB), Facultat de F\'{\i}sica, Universitat de Barcelona, Mart\'i i Franqu\`es 1, E-08028 Barcelona, Spain}

\date{\today}

\begin{abstract}
Resolving two closely spaced images is a classic problem of observation, from microscopy to astronomy, where the limit is set by diffraction in the instrument and quantified by the Rayleigh and Sparrow criteria. Gravitational-wave detectors cannot separate images on the sky, but they record the waveform in time, so lensed gravitational waves are resolved, if at all, in time. We study this for the two images that merge at a fold caustic, whose interference is described by the Airy-type uniform and transitional approximations. 
We ask when a matched-filter search can resolve the two images, and which waveform model describes the signal there. The answer is governed by a single parameter, ${R=\Delta t_f/\tau_c}$, the fold time delay in units of the width of the matched-filter autocorrelation of the source, the time-domain analogue of the point-spread function. 
We show that the signal-to-noise time series splits into two peaks for R above a threshold $R_c\simeq0.65$--$0.70$, well below $R=1$ and almost independently of the lens mass. Unlike in optics, the response is complex and the two images arrive with a relative Morse phase $\pi/2$.
We derive the threshold analytically as a Sparrow-type criterion from the whitened spectrum of the source.
For equal images the peak splits in a pitchfork bifurcation; unequal images unfold it into a cusp, and the threshold rises as $r^{2/3}$ with the amplitude asymmetry $r$ of the images, which explains its weak dependence on the lens mass.
Below the threshold, an unlensed template recovers the pair, but its source parameters are biased beyond the statistical error for signal-to-noise ratios $\rho\gtrsim40$. A doublet of two geometric-optics images misses the diffraction of the pair: with free parameters it restores the signal-consistency test, but for $R\lesssim2$ it returns biased lens parameters. The uniform approximation is needed there and, for loud events ($\rho\gtrsim50$), also for $R\approx0.4$--$4.4$, where the errors of both the doublet and the transitional approximation exceed the statistical error.
\end{abstract}

\keywords{gravitational waves, gravitational lensing, caustics, matched filtering}

\maketitle

\section{Introduction}
\label{sec:introduction}
Gravitational waves (GWs) from compact binary coalescences are now observed routinely. The network of the LIGO-Virgo-KAGRA (LVK) Collaboration, formed by Advanced LIGO~\cite{aasi15}, Advanced Virgo~\cite{acernese15} and KAGRA~\cite{kagra21}, has brought the number of candidates to over 300 in the fifth Gravitational-Wave Transient Catalog (GWTC-5.0)~\cite{gwtc5-intro}, with public data~\cite{gwtc5-data}, and its sensitivity has improved again in the fourth observing run (O4)~\cite{O4a-Intro,capote25,virgoO4-26}. Lensed GWs are therefore likely to be observed in the coming years~\cite{Wierda21,Barsode26_prospects}.

LVK searches for lensed signals in the data of the first three observing runs~\cite{lensingO3a,lensingO3b} and of the first part of O4~\cite{lensingO4a} have found no confident detection, although GW231123\_135430 has been identified as a particularly interesting candidate~\cite{lensingO4a,GW231123-LVK}. Its lensing interpretation has since been studied in detail, with models ranging from point-mass lenses to a general superposition of images and with tests of waveform systematics~\cite{Chan25_GW231123,Goyal25_GW231123,Chakraborty25_GW231123,Cheung26_GW231123,Hegde26_GW231123,Liu26_GW231123,Cuceu26_GW231123}, and compared with other explanations, such as two overlapping signals~\cite{Hu25_GW231123}. When the time delays between lensed images exceed the wave period, the images add as in geometrical optics (GO), each with its own magnification and phase. Away from caustics the delays grow with the lens mass, so wave-optics effects appear only for sufficiently low-mass lenses~\cite{takahashi03,tambalo22a}. A caustic is the curve in the source plane on which the GO magnification diverges and two images merge. Near it the delay between the merging images vanishes, and the GO approximation breaks down~\cite{nakamura99,ezquiaga-holz-21,berry21,choi21} for any lens mass. The width of the region where it fails, the caustic width, is a scale of its own: it is the distance from the caustic at which the delay of the pair reaches a quarter of the wave period, and it scales as $(M_{Lz}f)^{-2/3}$ in units of the Einstein radius~\cite{moreso-2025}. It is negligible for electromagnetic (EM) waves, but not for GWs.

For EM waves the magnification at a caustic is limited by the finite size of the source: individual stars crossing the caustics of galaxy clusters reach $\mu\gtrsim10^3$~\cite{kelly18,welch22,Weisenbach2024}, and caustic crossings probe the size and structure of quasar accretion disks and broad-line regions~\cite{Vernardos2024}; near a fold, the flux ratio of the two merging images reveals small-scale structure in the lens~\cite{keeton05}. For GWs the source, a compact binary, is effectively a point, and the magnification is limited instead by diffraction: for a fold it scales as $\mu_{\max}\propto(M_{Lz}f)^{1/3}$~\cite{nakamura99,moreso-2025} and reaches only a few to a few tens for the lenses considered here. It is therefore moderate and frequency dependent, and it distorts the waveform rather than simply scaling it. Such signals would still reach beyond the usual detection horizon~\cite{dai17,ng18}, and their distortions would identify them as lensed without an EM counterpart~\cite{lo-rico24,ezquiaga25}; near the caustics of galaxies and clusters, microlenses and dark matter subhalos leave further imprints on them~\cite{diego19,vujeva25}. If the lensing is not recognised, it biases the inferred distance and mass of the source \cite{mishra23a, ezquiaga25}.

Studies of GW lensing near caustics have focused on modeling the transmission factor~\cite{lo-rico24,ezquiaga25,moreso-2025}. Full wave-optics codes such as GLoW~\cite{villarrubia24}, FIONA~\cite{fiona26} and GWLens~\cite{gwlens} compute it numerically for a given lens model, but each evaluation depends on the lens model and its parameters, which a GW observation does not constrain directly, and is costly to repeat at every step of a search or parameter-estimation run. Near a caustic, however, a simpler description is possible, because the behaviour of the merging images there is universal: it is set by the type of caustic rather than by the lens~\cite{berry80iv}. In our previous work~\cite{moreso-2025} we built on this the Uniform Approximation (UA), a closed-form expression that depends only on the GO observables of the merging images, their time delay and magnifications. It remains valid close to caustics, reduces to the Transitional Approximation (TA)~\cite{berry80iv} at the fold and to GO away from it, and connects the two smoothly.

Whether a detector sees the pair as a single, diffraction-shaped waveform or as two separate GO images is a question of resolution, and resolution means different things depending on the type of wave. For EM waves the images are separated on the sky, and whether they are resolved is set by the diffraction limit of the telescope, $\theta_{\min}\simeq1.22\,\lambda/D$ for a circular aperture $D$~\cite{born-wolf-03}. In practice the detector can set a coarser limit. Gaia declares a close pair of stars resolved onboard only when its sampled image shows two local maxima~\cite{DeBruijne15}, a count of peaks also used in the ground processing of its latest data release~\cite{GaiaDR4}. Its pixels are wider than the Nyquist spacing $\lambda/(2D)$ at visible wavelengths, so the image is undersampled and its resolution is set by the pixels rather than by $\lambda/D$. GW detectors localize sources only to degrees, but they record the strain as a time series with sub-millisecond timing~\cite{gwtc5-methods}, so lensed GW images are resolved, if at all, in time. This resolution is again limited by diffraction, now in the time domain: the response of the matched filter to a single signal is the autocorrelation of the source, the Fourier transform of its spectrum weighted by the detector noise, and two signals closer than a fraction of order unity of its width $\tau_c$ merge into one peak. Unlike the Gaia image, the strain is finely sampled. At the 4096\,Hz used in most analyses, $\tau_c$, a few milliseconds, spans tens of samples, so the sampling rate does not limit the resolution. The width is set by the bandwidth of the signal, just as the angular resolution is set by the aperture, and the onset of two peaks is the analogue of the Sparrow criterion of optics~\cite{sparrow16}; for two coalescing fold images seen through a finite aperture, the same question has been studied in optics~\cite{berry07}. (The arrival time of a single signal is measured much more precisely, to about $\tau_c$ divided by the signal-to-noise ratio (SNR)~\cite{fairhurst09}.) For EM lensing the diffraction by the lens and the resolution of the instrument act on unrelated scales; for GW lensing near a caustic they are set by the same frequencies, so the images become separable in time just where the diffraction by the lens ceases to matter.

Where this happens matters for any downstream analysis: parameter estimation, template choice, even whether a search logs one trigger or two. Yet the boundary between a single waveform and two images has been set by hand rather than derived. It has been identified with the caustic width~\cite{moreso-2025} or, qualitatively, with the width of the autocorrelation~\cite{lo-rico24,chan-li26,roy26}. Studies of searches model the interference of the two images and how it affects their detection~\cite{chan-seo-25,chan-li26,wadekar26,roy26}, but do not fix where the images separate. They describe the pair by a geometric-optics doublet with free delay, amplitude ratio and phase, a free doublet, which has no diffraction; whether it describes a pair that is not resolved has not been tested. 
A similar question arises in next-generation detectors, where signals from independent sources will overlap with free relative delay, amplitude ratio and phase; there the boundary between resolvable and confused signals is mapped by injection campaigns or set by the trigger-clustering window of the pipeline~\cite{samajdar21,relton22,janquart23}.

Our situation is more constrained, and that is what makes a first-principles answer possible. Near a fold the delay and the magnifications of the two images are not free parameters: they follow from the lens and the distance of the source from the fold, the magnifications are nearly equal, and the relative Morse phase is always $\pi/2$ (Sec.~\ref{sec:lensing}). Whether the images are resolved can therefore be predicted rather than mapped, and we find that it is governed mainly by a single combination, the ratio $R=\Delta t_{f}/\tau_c$ of the delay of the fold pair to the time resolution of the matched filter. The fold is the generic caustic, and near it every lens looks the same up to two expansion coefficients; the lens enters otherwise only through its other images. We use a binary lens of two equal point masses, a simple lens with fold caustics, as a concrete example.

Section~\ref{sec:signals} describes the lensed signals and their matched filtering with unlensed templates. In Sec.~\ref{sec:resolvability} we show that the SNR series splits into two peaks at $R_c\simeq0.65$--$0.70$ for the two sources studied, derive this threshold from the spectrum of the source, and describe what an unlensed analysis sees. 
In Sec.~\ref{sec:models} we compare three templates with the UA: the unlensed template, TA, and the Morse doublet (MD), which is a geometric-optics doublet with the delay, magnifications and Morse phase of the fold pair. We do this as a function of R, the lens mass and the SNR, and include the effect on the signal-consistency test.
We show that a free doublet absorbs the diffraction of the pair into biased lens parameters, whereas the UA, with the same two parameters as MD, describes it. In Sec.~\ref{sec:discussion} we discuss the consequences for searches and parameter estimation. Throughout we use the O4 detector sensitivity.

\section{Lensing near a fold caustic of a binary lens}
\label{sec:lensing}

\begin{figure*}[t]
    \centering
    \includegraphics[width=\textwidth]{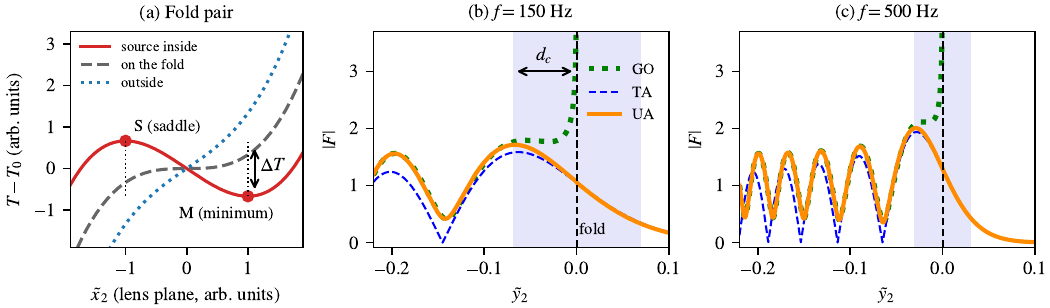}
    \caption{The fold pair. (a) Time-delay function along the direction transverse to the fold for a source inside the caustic (two stationary points: the minimum M and the saddle S, separated by the delay $\Delta T$), on the fold (they merge) and outside it (none). (b), (c) Amplitude $|F|$ of the fold pair for a source moving across the fold at $f=150$ and $500$\,Hz ($b=0.7$, $M_{Lz}=5000\,M_\odot$, from Ref.~\cite{moreso-2025}): geometrical optics (GO, two images) diverges at the fold; the transitional approximation (TA) is finite but has nulls where the UA has partial minima, because the two images have unequal amplitudes; the uniform approximation (UA) is accurate throughout. The shaded band is the caustic width $2d_c$, which narrows as $f^{-2/3}$.}
    \label{fig:fold}
\end{figure*}

We consider GWs lensed by a binary mass lens (BML), two point masses $M_1$ and $M_2$ in the thin-lens approximation, with the setup and notation of Ref.~\cite{moreso-2025}. The lens plane is scaled with the Einstein radius of the total mass $M_L=M_1+M_2$,
\beq
    R_{\rm E}=\sqrt{\frac{4GM_L}{c^2}\,\frac{d_{LS}\,d_L}{d_S}},
\label{R_Einst}
\eeq
where $d_L$, $d_S$ and $d_{LS}$ are the angular-diameter distances to the lens, to the source and between them, so that $\mathbf{x}=\boldsymbol\xi/R_{\rm E}$ for a position $\boldsymbol\xi$ on the lens plane. The position of the source is described by $\mathbf{y}=\boldsymbol\eta\,d_L/(R_{\rm E}\,d_S)$, the projection onto the lens plane of its position $\boldsymbol\eta$ in the source plane, in the same units. The $x_1$ axis joins the two masses, which are at $\mathbf{x}=(\pm b,0)$; $2b$ is their dimensionless separation. We use equal masses and $b=0.7$, and take the lens as static during the signal.

The lens acts on the waveform through the transmission factor $F(f,\mathbf{y})$,
\beq
    \tilde h_{\rm L}(f) = F(f,\mathbf{y})\,\tilde h_{\rm UL}(f),
\label{lensed_strain}
\eeq
where tildes denote Fourier transforms and $\tilde h_{\rm UL}$ is the unlensed waveform. $F$ depends on the frequency through $w=2\pi f\,t_M$, with the characteristic lensing time
\beq
    t_M=\frac{2R_{\rm S}}{c}\simeq1.97\times10^{-5}\,{\rm s}\;\frac{M_{Lz}}{M_\odot},
\label{tM}
\eeq
where $R_{\rm S}=2GM_{Lz}/c^2$ and $M_{Lz}=(1+z_L)M_L$ is the redshifted lens mass. It is the Fresnel--Kirchhoff diffraction integral over the lens plane~\cite{moreso-2025}\footnote{In our code we take the complex conjugate, $F^*$, i.e.\ we replace $\ii$ by $-\ii$, to follow the Fourier-transform convention of the LVK software libraries~\cite{lalsuite-fourier}.},
\beq
    F(w,\mathbf{y})=\frac{w}{2\pi\ii}\iint e^{\ii wT(\mathbf{x},\mathbf{y})}\,\dd^2\mathbf{x},
\label{eq:F-adim}
\eeq
where, for equal masses, the dimensionless time delay is
\begin{align}
    T(\mathbf{x},\mathbf{y})={}&\tfrac12\left[(x_1-y_1)^2+(x_2-y_2)^2\right]\notag\\
    &-\tfrac14\ln\left[(x_1^2+x_2^2+b^2)^2-4x_1^2b^2\right].
\label{eq:t_pre_expansion}
\end{align}
$T$ is the travel time of a ray crossing the lens plane at $\mathbf{x}$, in units of $t_M$ and up to a constant that depends only on $\mathbf{y}$ and drops out of $|F|$ and of the delays between images. The transmission factor therefore depends on the frequency and on the lens mass only through $w$, and on the lens geometry through $b$ and $\mathbf{y}$.

\subsection{Geometrical optics.}
For $w|T_i-T_j|\gg1$ the integral is dominated by its stationary points, the images $j$ at $\mathbf{x}_j$ with $T_j\equiv T(\mathbf{x}_j,\mathbf{y})$, and
\beq
    F_{\rm GO}(w,\mathbf{y})=\sum_j|\mu_j|^{1/2}\exp\!\left[\ii wT_j-\ii\pi n_j/2\right].
\label{F_GO}
\eeq
Here $\mu_j=[\det\hat K(\mathbf{x}_j)]^{-1}$ is the magnification of image $j$, with the Hessian of the time delay
\beq
    \hat K=\left[\frac{\partial^2T}{\partial x_a\partial x_b}\right],\qquad a,b=1,2,
\label{eq:hessian}
\eeq
and $n_j=0,1,2$ is the Morse index of a minimum, a saddle point and a maximum of $T$, respectively. For the fold pair the relative Morse index is $\Delta n=n_S-n_M=1$, a relative phase $\pi/2$; LVK analyses write the Morse phase as $\pi n_j$, with $n_j=0,1/2,1$~\cite{lensingO4a}. The source has five images inside the caustic of the binary lens and three outside it.

\subsection{Fold caustic.}
Near a fold, $\det\hat K\to0$ for two of the images, a minimum M and a saddle S: they approach each other as the source nears the caustic and merge on the critical curve, while $|\mu_{M,S}|\to\infty$ and GO fails (Fig.~\ref{fig:fold}). The remaining images are far from the fold and stay well described by GO. Let $\tilde y_2=y_2-y_2^0$ be the distance of the source, projected on the lens plane, from the fold, which is at $y_1=0$, $y_2=y_2^0\simeq0.2215$ for $b=0.7$; $\tilde y_2<0$ inside the caustic, where the fold pair exists, and $\tilde y_2>0$ outside it. With $\tilde x_2=x_2-x_2^0$ the coordinate of the lens plane measured from the critical point, $T_0$ the value of $T$ there, and $T_{11}$ and $T_{222}$ the second derivative with respect to $x_1$ and the third with respect to $x_2$, evaluated at the fold, the time delay is, to lowest order,
\beq
    T\simeq T_0-\tilde x_2\tilde y_2+\tfrac12T_{11}x_1^2+\tfrac16T_{222}\,\tilde x_2^3 .
\label{eq:fold_expansion}
\eeq
For this lens $T_{222}<0$ and $T_{11}=2$, so Eq.~\eqref{eq:fold_expansion} has two stationary points for $\tilde y_2<0$, the images M and S, with a delay between them, to lowest order in $|\tilde y_2|$,
\beq
    T_S-T_M\simeq\frac43\,\frac{|\tilde y_2|^{3/2}}{\rho_c^{1/2}},\qquad\rho_c\equiv\frac{|T_{222}|}{2},
\label{eq:DT_fold}
\eeq
so that the physical delay is $\Delta t_f=t_M(T_S-T_M)$. The exact delay, computed from the positions of the two images, exceeds Eq.~\eqref{eq:DT_fold} by $0.2\%$ at $|\tilde y_2|=0.01$ and by $2\%$ at $|\tilde y_2|=0.1$, the edge of the region considered here. For equal masses
\beq
    \rho_c=2\sqrt2\,q^{-3}\,(8b^2-q)\,(q-2b^2)^{1/2},\qquad q=\sqrt{1+8b^2}-1,
\label{eq:rho_c_b}
\eeq
which gives $\rho_c\simeq2.063$ for $b=0.7$.

The Transitional Approximation (TA)~\cite{berry80iv} results from inserting Eq.~\eqref{eq:fold_expansion} in Eq.~\eqref{eq:F-adim}: the integral over $x_1$ is Gaussian and that over $\tilde x_2$ gives the Airy function $\mathrm{Ai}$,
\beq
    F_{\rm TA}=\sqrt{\frac{2\pi}{|T_{11}|}}\;e^{\ii(wT_0-\pi/4)}\,\rho_c^{-1/3}\,w^{1/6}\,\mathrm{Ai}\!\left[\left(\frac{w^2}{\rho_c}\right)^{1/3}\tilde y_2\right].
\label{eq:TA_w}
\eeq
It is finite at the fold but accurate only close to it.
The Uniform Approximation (UA)~\cite{moreso-2025} is valid at any distance from the fold: it writes the field as a combination of $\mathrm{Ai}$ and its derivative $\mathrm{Ai}'$, whose coefficients are fixed by matching to the GO quantities $\mu_{M,S}$ and $T_{M,S}$ of the pair. For a source inside the caustic,
\begin{align}
    F_{\rm UA}={}&\sqrt\pi\,|\mu_M|^{1/2}e^{\ii w\tau_0}\Big\{e^{-\ii\pi/4}(w\tau)^{1/6}\big(1+\sqrt{\mu_{\rm rel}}\big)\notag\\
    &\times\mathrm{Ai}\!\left[-(w\tau)^{2/3}\right]-e^{\ii\pi/4}\,(w\tau)^{-1/6}\notag\\
    &\times\big(1-\sqrt{\mu_{\rm rel}}\big)\mathrm{Ai}'\!\left[-(w\tau)^{2/3}\right]\Big\},
\label{eq:F_UA}
\end{align}
with $\tau=\tfrac34(T_S-T_M)$, $\tau_0=\tfrac12(T_S+T_M)$ and $\mu_{\rm rel}=|\mu_S/\mu_M|$ the relative magnification of the pair, as in the strong-lensing case of well-separated images~\cite{janquart21}. 
Outside the caustic the two images become a complex-conjugate pair, of which only the decaying one is kept (Sec.~IV of Ref.~\cite{moreso-2025}). The TA follows from the UA by dropping the $\mathrm{Ai}'$ term and using the leading-order fold quantities, and then the two images have equal amplitude; this is the origin of the difference between the TA and the UA in Fig.~\ref{fig:fold} and it is used in Secs.~\ref{sec:mismatch} and~\ref{sec:models}.

The region around the fold where the pair is affected by diffraction is the caustic width $2d_c$. The distance $d_c$ is that from the fold to the first interference maximum of the pair inside the caustic, reached when $w(T_S-T_M)=\pi/2$ (the Morse phase between S and M included). With Eq.~\eqref{eq:DT_fold},
\beq
    d_c=\left(\frac{3\pi}{8}\right)^{2/3}\rho_c^{1/3}\,w^{-2/3}\propto(f\,t_M)^{-2/3}.
\label{eq:caustic_width}
\eeq
The exponent $-2/3$ is universal for a fold. The derivations, and the cusp and the images of the binary lens, are in Ref.~\cite{moreso-2025}.
\section{Lensed signals and matched filtering}
\label{sec:signals}\label{sec:waveform}\label{sec:mismatch}
We now build the lensed signal of a source near the fold and introduce the matched-filter quantities used in the rest of the paper: the width $\tau_c$ of the matched-filter response, which sets its time resolution, and the match between a lensed signal and an unlensed template.

\subsection{Lensed signal}
\label{subsec:signal}
\begin{figure}
    \centering
    \includegraphics[width=0.85\columnwidth]{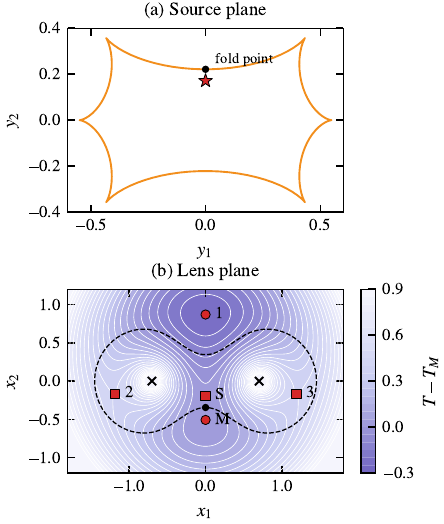}
    \caption{Image configuration of the BML considered in this work (equal masses, $b=0.7$). (a) Source plane: the caustic, the fold point (dot) and the source at $\tilde y_2=-0.05$ (star). (b) Lens plane: the time delay $T-T_M$ for that source (colour), the critical curve (dashed), the lens masses (crosses), the critical point of the fold (dot) and the five images (circles: minima; squares: saddles). The isolated images arrive at $T_j-T_M=-0.24$ (image 1) and $+0.40$ (images 2 and 3), whereas the fold pair is separated by only $T_S-T_M=0.01$.} 
    \label{fig:images}
\end{figure}

When the source lies near a fold caustic, the BML image configuration~\cite{schneider-weiss-86} decomposes into three isolated images and the fold pair (Fig.~\ref{fig:images}). Image 1 is a minimum, images 2 and 3 are saddle points placed symmetrically about the axis $x_1=0$, and the fold pair consists of the minimum M and the saddle S of Sec.~\ref{sec:lensing}. The isolated images persist across the caustic, whereas M and S exist as real images only inside it. For the lens masses considered, the delays involving the isolated images satisfy $w|\Delta T|\gg1$ in the whole band, $20$--$1000$\,Hz, so they are described by GO; the fold pair is described by the UA~\cite{moreso-2025}. The transmission factor is the coherent sum
\beq
    F_{\rm BML}(w,\mathbf{y}) = \sum_{j\in\mathcal{I}} |\mu_j|^{1/2} \exp\left[ \ii wT_j-\frac{\ii\pi n_j}{2} \right] + F_{\rm UA}(w,\mathbf{y}),
    \label{eq:F_BML}
\eeq
where $\mathcal{I}$ denotes the three isolated images and $F_{\rm UA}$ is evaluated on the appropriate side of the caustic. This construction agrees with a full-wave solution computed with \textsc{GWLens}~\cite{gwlens}, except at the lowest frequencies of the band, where the GO condition for the isolated images starts to fail (Appendix~\ref{app:validation}). The isolated images affect the fold pair only for light lenses: they change its optimal SNR by more than $0.1\%$ below $M_{Lz}\sim5\times10^5\,M_\odot$ (see below).

Because the source crosses the caustic along the symmetry axis $y_1=0$, images 2 and 3 have identical delays and Morse phases. They arrive simultaneously and add coherently, so at most four distinct arrival times appear in the signal although there are five images.

\textit{Source.} Throughout, the unlensed signal is a binary black hole with detector-frame masses $m_1=35\,M_\odot$ and $m_2=30\,M_\odot$ and aligned spins $\chi_{1z}=0.3$, $\chi_{2z}=0.2$, generated with \texttt{IMRPhenomD}~\cite{husa16,khan16}, and the noise is the O4 high-sensitivity curve of the LIGO detectors~\cite{lvk-scenarios20}\footnote{We use the noise power spectral density (PSD) provided in \texttt{aLIGO\_O4high.txt}, corresponding to the sensitivity curve adopted for O4 simulations, as described in LIGO Document \href{https://dcc.ligo.org/LIGO-T2000012/public}{T2000012-v2}.}. The lensed signal follows from Eq.~\eqref{lensed_strain}, and time-domain waveforms from an inverse Fourier transform.

\textit{Fold delay and characteristic frequency.} The physical delay between the fold images is $\Delta t_f\equiv t_M(T_S-T_M)$, computed from the exact positions of the two GO images of the pair; to leading order in $|\tilde y_2|$, from Eq.~\eqref{eq:DT_fold},
\begin{equation}
    \Delta t_f\simeq\frac{4}{3}\frac{|\tilde{y}_2|^{3/2}}{\rho_c^{1/2}}\,t_M ,
    \label{eq:Dtd_fold}
\end{equation}
and depends only on the lens mass and on the distance $|\tilde y_2|$ of the source from the fold. 
Diffraction affects the pair at frequencies for which the source lies within the caustic width, $|\tilde y_2|<d_c(f)$, i.e.\ below the characteristic frequency
\begin{equation}
    f_w\equiv\frac{1}{4\Delta t_f}\simeq\frac{3}{16\,t_M}\,\rho_c^{1/2}|\tilde y_2|^{-3/2},
    \label{eq:f_dc}
\end{equation}
where the second form follows from Eq.~\eqref{eq:Dtd_fold}, or equivalently by solving $d_c(f_w)=|\tilde y_2|$ with Eq.~\eqref{eq:caustic_width}.
At $f=f_w$ the phase difference between the fold images is $2\pi f_w\Delta t_f=\pi/2$, the first interference maximum that defines $d_c$. The pair is diffractive in the whole band if $f_w>1000$\,Hz and is a pair of GO images in the whole band if $f_w<20$\,Hz; in between, the band spans the transition.
The fold delay is the quantity that will control resolvability (Sec.~\ref{sec:resolvability}). 

\textit{The UA in observables.} Since $w\tau=\tfrac{3\pi}{2}f\Delta t_f$, Eq.~\eqref{eq:F_UA} depends on the pair only through $\Delta t_f$ and $\mu_{\rm rel}$, apart from the magnification and the arrival time of the minimum. Normalised to the minimum image, $F_{\rm UA}/(|\mu_M|^{1/2}e^{\ii wT_M})$, it reduces for $f\gg f_w$, through the asymptotic forms of $\mathrm{Ai}$ and $\mathrm{Ai}'$, to the geometric-optics doublet
\beq
    F_{\rm MD}=1+\sqrt{\mu_{\rm rel}}\;e^{\ii(2\pi f\Delta t_f-\pi/2)},
    \label{eq:F_doublet}
\eeq
which we call the Morse doublet (MD), since its relative phase is fixed at the Morse value $\pi/2$; at the fold, $\Delta t_f\to0$, the UA reduces instead to TA~\cite{berry80iv}. Searches for lensed pairs use the same doublet with a free relative phase~\cite{chan-li26,wadekar26,roy26}, a free doublet. The UA thus has the same two lens parameters as MD, $\Delta t_f$ and $\mu_{\rm rel}$, and adds only the diffraction of the pair below $f_w$, which MD misses; it is a closed-form function of frequency, as cheap to evaluate as MD.

\textit{Time-domain waveforms.} As the source moves away from the fold, the pair goes from a single diffraction-shaped signal ($f_w\gtrsim1000$\,Hz) to two GO images ($f_w\lesssim20$\,Hz) that still overlap in the strain, because $\Delta t_f$ is much shorter than the signal (Appendix~\ref{app:td_waveforms}). Whether a matched filter sees one image or two is a different question, decided at delays of a few milliseconds (Sec.~\ref{sec:resolvability}).

\subsection{Matched filter and its time resolution}
\label{subsec:MF}

Matched filtering correlates the detector data with a bank of model waveforms, the template bank~\cite{finn92,cutler94,owen96,owen99,gwtc5-methods}. Our templates are generated with \texttt{IMRPhenomD}, which describes aligned-spin binary black holes on quasi-circular orbits; the intrinsic parameters of the bank are the detector-frame masses $m_i$ and the spin components along the orbital angular momentum, $\chi_{iz}$. The complex correlation~\cite{allen12} between the data and the $j$-th template, as a function of time, is
\begin{equation}
    z_j(t) = 4\int_{f_{\rm min}}^{f_{\rm max}} \frac{\tilde{d}(f)\,\tilde{h}_j^{*}(f)}{S_n(f)}\, e^{2\pi \mathrm{i}ft}\,df,
    \label{eq:zj}
\end{equation}
where $\tilde{d}$ and $\tilde{h}_j$ are the Fourier transforms of the data and of the template, $S_n(f)$ is the one-sided noise PSD, and $[f_{\rm min},f_{\rm max}]=[20,1000]$\,Hz. The SNR time series is
\begin{equation}
    \rho_j(t)=\frac{|z_j(t)|}{\sqrt{\langle h_j,h_j\rangle}},
    \qquad
    \langle a,b\rangle \equiv 4\,\mathrm{Re}\int_{f_{\rm min}}^{f_{\rm max}}\frac{\tilde a(f)\,\tilde b^*(f)}{S_n(f)}\,df ,
    \label{eq:snr}
\end{equation}
with the noise-weighted inner product $\langle a,b\rangle$. A candidate event is identified when $\rho_j(t)$ exceeds a threshold~\cite{allen12,usman16,gwtc5-methods}. The largest SNR is obtained when the template equals the signal $h$~\cite{flanagan98},
\begin{equation}
    \rho_{\rm opt}=\sqrt{\langle h,h\rangle}.
    \label{eq:rhoopt}
\end{equation}
The time resolution of the SNR time series is set by the noise-weighted autocorrelation of the waveform,
\begin{equation}
    C(\tau)=\frac{\int_{f_{\rm min}}^{f_{\rm max}}W(f)\,e^{2\pi\mathrm{i}f\tau}\,df}{\int_{f_{\rm min}}^{f_{\rm max}}W(f)\,df},\qquad W(f)=\frac{|\tilde h(f)|^2}{S_n(f)} ,
    \label{eq:autocorr}
\end{equation}
which is the output of Eq.~\eqref{eq:zj} for noise-free data containing only $h$, filtered with $h$ itself, divided by its peak value, $\langle h,h\rangle=4\int W\,df$; $W$ is the whitened spectrum of the source. $|C(\tau)|$ is maximal at $\tau=0$, where $C(0)=1$, and $C(-\tau)=C(\tau)^*$. We define its width $\tau_c$ as the full width at half maximum (FWHM) of $|C(\tau)|$; for our source $\tau_c=5.233$\,ms\footnote{The width of $\mathrm{Re}\,C$ at half maximum is about $1.8$ times smaller: for a $30+30\,M_\odot$ source and design sensitivity it is $2.9$\,ms, the $\approx3$\,ms quoted in Ref.~\cite{lo-rico24}, whereas the width of $|C|$ is $5.3$\,ms. The peaks of $|z(t)|$ that a search sees have the width of $|C|$.}. Beyond the central peak $C(\tau)$ has sidelobes, of relative height about $0.4$ for this source, set by the source and not by the lens: they come from the edges of its whitened spectrum (Appendix~\ref{app:sidelobes}). They can mimic a second image, which is why we calibrate the onset of resolvability rather than reading it off the number of peaks (Sec.~\ref{subsec:Rc}).

\subsection{Mismatch between lensed and unlensed waveforms}
\label{subsec:mismatch}

The match between two waveforms~\cite{owen96,lindblom08} is their normalized overlap, maximized over a relative time offset $t$ and phase offset $\phi_0$ applied to the unlensed waveform, $\tilde h_{\rm UL}^{(t,\phi_0)}(f)=\tilde h_{\rm UL}(f)\,e^{-\mathrm{i}(2\pi ft+\phi_0)}$:
\begin{equation}
    \mathcal{M}(h_{\rm L},h_{\rm UL}) = \max_{t,\,\phi_0} \frac{\langle h_{\rm L},h_{\rm UL}^{(t,\phi_0)}\rangle}{\sqrt{\langle h_{\rm L},h_{\rm L}\rangle\langle h_{\rm UL},h_{\rm UL}\rangle}},
    \label{eq:mismatch}
\end{equation}
and the mismatch is $1-\mathcal{M}$. The offsets change only the phase of $\tilde h_{\rm UL}$, so the denominator does not depend on them, and the numerator is $\mathrm{Re}[e^{\mathrm{i}\phi_0}z(t)]$, with $z(t)$ the matched-filter output for noise-free data $\tilde d=\tilde h_{\rm L}$ and template $\tilde h_{\rm UL}$. Its maximum over $\phi_0$ is $|z(t)|$, so that
\begin{equation}
    \mathcal{M}=\frac{\max_t|z(t)|}{\sqrt{\langle h_{\rm L},h_{\rm L}\rangle\langle h_{\rm UL},h_{\rm UL}\rangle}}=\frac{\max_t\rho(t)}{\rho_{\rm opt}}, 
    \label{eq:match_z}
\end{equation}
i.e., the match is the fraction of the optimal SNR of the lensed signal recovered by the unlensed template.

\begin{figure}[t]
    \centering
    \includegraphics[width=\columnwidth]{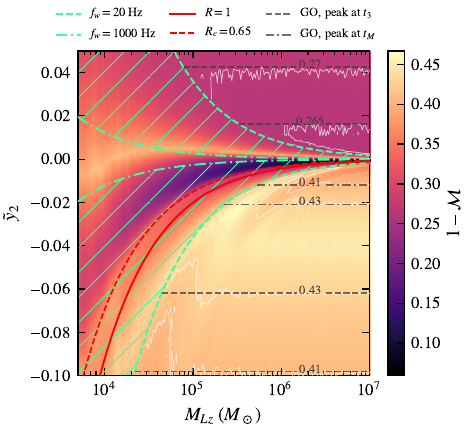}
    \caption{Mismatch $1-\mathcal{M}$ between the lensed signal including all five images and the unlensed waveform used to generate it through Eq.~\eqref{lensed_strain}, as a function of $M_{Lz}$ and the distance of the source from the fold, $\tilde y_2$. Hatched: transition band $20<f_w<1000$\,Hz, bounded by $f_w=20$\,Hz (dashed green) and $f_w=1000$\,Hz (dash-dotted green); outside it the pair is diffractive (near the caustic) or a pair of GO images. Red: $R=1$ (solid) and the two-peak threshold $R_c$ (dashed) of Sec.~\ref{sec:resolvability}. Grey lines: GO plateaus, Eq.~\eqref{eq:match_GO}, with the template peaking at image 2+3 (dashed) or at the fold minimum (dash-dotted). White: contours of $1-\mathcal M$ at the values of the grey lines, drawn only in the GO region. $\tilde{y}_2<0$: source inside the caustic.}
    \label{fig:Mismatch_analysis}
\end{figure}

\begin{figure*}[t]
    \centering
    \includegraphics[width=0.95\textwidth]{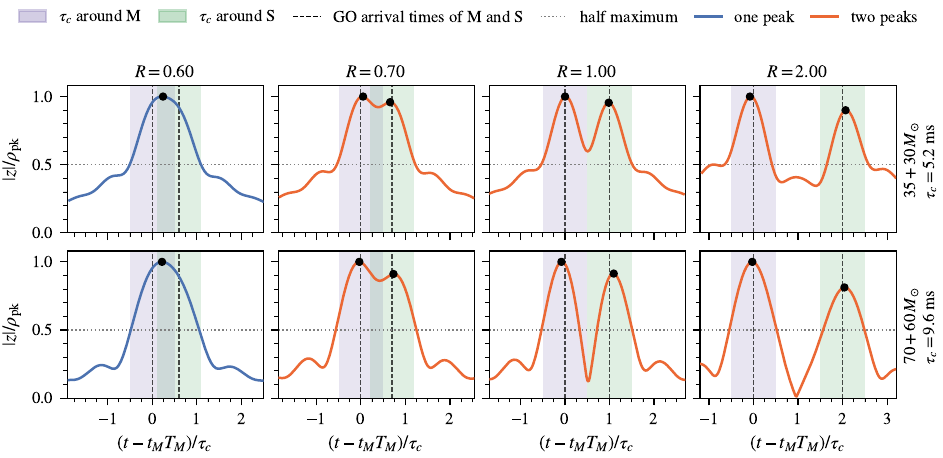}
    \caption{Matched-filter output $|z(t)|$ of the unlensed template, in units of its maximum $\rho_{\rm pk}$, for the noise-free lensed signal at $M_{Lz}=10^6\,M_\odot$, for $R=0.6$, $0.7$, $1$ and $2$ (columns) and for the $35+30\,M_\odot$ (top) and $70+60\,M_\odot$ (bottom) sources. Time is measured from the GO arrival time $t_MT_M$ of the fold minimum in units of $\tau_c$, so the saddle arrives at $(t-t_MT_M)/\tau_c=R$ (dashed lines). Shaded: bands of width $\tau_c$ centred on the arrival times of the two images. Blue: one peak; orange: two peaks; dots: the peaks above half maximum (dotted line). The shoulders at about $0.4$ of the maximum for $35+30\,M_\odot$ are sidelobes of $|C|$ (Appendix~\ref{app:sidelobes}).}
    \label{fig:three_panels}
\end{figure*}

Figure~\ref{fig:Mismatch_analysis} shows the mismatch on a grid of $200\times130$ points spanning $M_{Lz}\in[5\times10^3,10^7]\,M_\odot$ and $\tilde{y}_2\in[-0.1,0.05]$. The change from the near-caustic behaviour to the GO plateaus occurs in a band that runs parallel to the curves of constant $R$, with its steepest part near $R_c$ rather than $R=1$. Its two limits have closed forms. In the GO regime every image contributes a time-shifted copy of $h_{\rm UL}$, and when the images are separated by much more than $\tau_c$ the template aligns with the most magnified image, while the other images contribute only to the norm of the signal (their cross terms, proportional to $C(\Delta t)$, vanish, so the squared SNRs of the images add), so that
\begin{equation}
    \mathcal{M}=\frac{\max_j|\mu_j|^{1/2}}{\left(\sum_j|\mu_j|\right)^{1/2}},
    \label{eq:match_GO}
\end{equation}
which depends only on the magnifications; images 2 and 3, which arrive together, count as one image of amplitude $2|\mu_3|^{1/2}$, and the most magnified image is either this pair or, close to the caustic, the fold minimum (black lines in Fig.~\ref{fig:Mismatch_analysis}). In the diffractive regime the fold pair is unresolved ($R<0.05$) and described by the TA, Eq.~\eqref{eq:TA_w}, which as a function of frequency reads
\begin{equation}
    |F_{\rm TA}(f)|=B\,f^{1/6}\,\mathrm{Ai}\!\left(s\,f^{2/3}\right),
    \label{eq:F_TA_abs}
\end{equation}
with $B=(2\pi)^{2/3}\rho_c^{-1/3}t_M^{1/6}/\sqrt{|T_{11}|}$ and $s=(2\pi t_M)^{2/3}\rho_c^{-1/3}\tilde{y}_2$. Its phase is linear in frequency and is absorbed by the time and phase offsets. The isolated images arrive more than $\tau_c$ away and contribute only their squared SNRs, through $P\equiv|\mu_1|+4|\mu_3|$. Denoting by $\overline{g}$ the average of $g(f)$ weighted by $|\tilde h_{\rm UL}(f)|^2/S_n(f)$ over the band, Eq.~\eqref{eq:match_z} gives
\begin{equation}
    \mathcal{M}=\frac{\overline{|F_{\rm TA}|}}{\sqrt{P+\overline{|F_{\rm TA}|^2}}} .
    \label{eq:match_TA}
\end{equation}
At the caustic, $s=0$ and $|F_{\rm TA}|=B\,\mathrm{Ai}(0)\,f^{1/6}$, so the match depends only on the magnifications, on $B$ and on the noise-weighted averages $\overline{f^{1/6}}$ and $\overline{f^{1/3}}$ of the unlensed signal. Between the two limits the match has no closed form and is computed numerically.

The mismatch map tells how much SNR an unlensed template loses, but not whether the fold pair is seen as one signal or two: the onset of resolvability lies inside the transition band of Fig.~\ref{fig:Mismatch_analysis}, where the match has no closed form. This is the subject of Sec.~\ref{sec:resolvability}.
\section{Resolvability of the fold pair}
\label{sec:resolvability}

Section~\ref{sec:signals} defined the delay $\Delta t_f$ of the fold pair and the width $\tau_c$ of the matched-filter response. Here we ask a sharper question: for which source positions does a matched filter see two images, and for which does it see a single merged signal? We show that the answer is controlled by one dimensionless number, that the transition does not occur where one would expect from $\tau_c$, and that it is only one of several scales that are often called ``resolution''.

\subsection{The resolvability parameter and the two-peak threshold}
\label{subsec:Rc}

We combine the lensing time delay of the fold pair, Eq.~\eqref{eq:Dtd_fold}, with the matched-filter resolution, Eq.~\eqref{eq:autocorr}, into
\begin{equation}
    R\equiv\frac{\Delta t_f}{\tau_c}.
    \label{eq:R_def}
\end{equation}
with $\Delta t_f$ the exact delay between the two images. The leading-order expression, Eq.~\eqref{eq:Dtd_fold}, underestimates $R$ by less than $0.7\%$ at $R_c$ for $M_{Lz}\geq3\times10^4\,M_\odot$ ($0.15\%$ at $3\times10^5$), much less than the variation of $R_c$ with the lens mass found below; scalings such as $\Delta t_f\propto M_{Lz}|\tilde y_2|^{3/2}$ and Eq.~\eqref{eq:y2c} are leading-order.
For a given source and noise curve $\tau_c$ is a single number ($5.233$\,ms for $35+30\,M_\odot$ and the O4 curve), whereas $\Delta t_f\propto M_{Lz}|\tilde y_2|^{3/2}$. The curve $R=\mathrm{const}$ is therefore a line in the $(M_{Lz},\tilde y_2)$ plane, $|\tilde y_2|\propto M_{Lz}^{-2/3}$, and $R=1$ lies at $|\tilde y_2|=0.56\,d_c(20\,\mathrm{Hz})$. Because $\Delta t_f=1/(4f_w)$, $R=1/(4f_w\tau_c)$ carries the same information as the characteristic frequency of Eq.~\eqref{eq:f_dc}: $f_w=20$\,Hz corresponds to $R=2.39$ and $f_w=1000$\,Hz to $R=0.048$.

Figure~\ref{fig:three_panels} shows the SNR time series of the unlensed template across the transition, for $M_{Lz}=10^6\,M_\odot$ and two sources, with time in units of $\tau_c$ from the arrival of the fold minimum. At $R=0.6$ the two images produce a single broadened peak, whose shape is not that of an unlensed chirp, so the recovered parameters are biased (Sec.~\ref{subsec:unlensed}). At $R=0.7$ a second, shallow peak has already appeared, although the two bands of width $\tau_c$ centred on the images still overlap. At $R=1$ and $2$ each image has its own peak. Over the whole grid the two peaks lie within $0.18\,\tau_c$ of the GO arrival times of the images, displaced by up to $0.1\,\tau_c$ by the tail of the other image's autocorrelation.

\begin{figure}[t]
    \centering
    \includegraphics[width=\columnwidth]{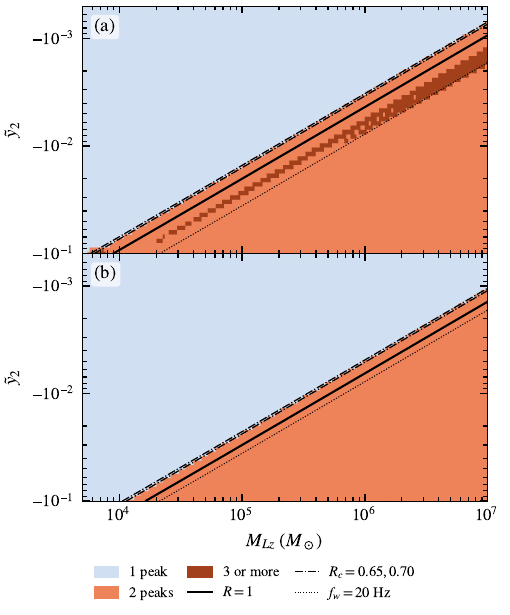}
    \caption{Number of local maxima of $|z(t)|$ above half of the maximum, for the noise-free lensed signal filtered with the unlensed template, on the grid of Fig.~\ref{fig:Mismatch_analysis}. (a) $35+30\,M_\odot$ ($\tau_c=5.23$\,ms); (b) $70+60\,M_\odot$ ($\tau_c=9.57$\,ms). Contours: $R=1$ (solid), $R_c=0.65$ and $0.70$ (dashed) and $f_w=20$\,Hz (dotted). The peaks split at $R_c$, not at $R=1$, for both sources. The band of three maxima at $R\approx1.4$--$2.5$ for $35+30\,M_\odot$ consists of sidelobes of $|C|$ (Appendix~\ref{app:sidelobes}), not of additional images; it is absent for $70+60\,M_\odot$, whose sidelobes are lower.}
    \label{fig:R1}
\end{figure}

To locate the onset of resolvability we count the local maxima of $|z(t)|$ above half of the maximum, with the noise-free lensed signal as data and the unlensed waveform as template, over the grid of Fig.~\ref{fig:Mismatch_analysis}. The result is shown in Fig.~\ref{fig:R1}. The fold pair is counted as resolved when $|z|$ has one maximum on each side of the midpoint between the images, each within $0.3\,\tau_c$ of its GO arrival time. The result does not change for tolerances between $0.2$ and $0.5\,\tau_c$. The second peak appears at
\begin{equation}
    R_c\simeq0.65\text{--}0.70,
    \label{eq:Rc}
\end{equation}
that is, at $\Delta t_f\simeq3.4$--$3.7$\,ms for our source, and not at $R=1$. The value depends only weakly on the lens
(row~6 of Table~\ref{tab:Rc_steps}). Changing the source to $70+60\,M_\odot$ moves $\tau_c$ from $5.2$ to $9.6$\,ms but leaves $R_c$ almost unchanged,
which shows that for these two sources $\tau_c$ is the right scale to divide by; in general $R_c$ depends on the spectrum of the source (Sec.~\ref{subsec:Rc_criterion}). In terms of the characteristic frequency, $R_c$ corresponds to $f_w=1/(4R_c\tau_c)\simeq68$--$74$\,Hz: the threshold lies inside the transition band of Fig.~\ref{fig:Mismatch_analysis}, and a fold pair can be resolved by the matched filter while diffraction still affects part of the band, $20<f_w\lesssim70$\,Hz.

\begin{table}[b]
    \centering
    \caption{The two-peak threshold $R_c$ for the two sources, found by bisection in $R$ on the number of peaks of $|z|$. Rows 1--4: the two-image model, Eq.~\eqref{eq:two_image_z}, with equal images and a real $C$ (row~1: a Gaussian of FWHM $\tau_c$; row~2: the $|C|$ of the source), and with the complex $C$ of the source, for equal images (row~3) and for the fold's amplitude ratio (row~4). Row~5: row~4 with the peak counter of Fig.~\ref{fig:R1} (4096\,Hz samples, shallowest dips ignored). Row~6: the full lensed signal, which adds diffraction. Row~7: as row~6, with TA instead of the UA. Rows 4--7 at $M_{Lz}=3\times10^5\,M_\odot$ ($\mu_{\rm rel}=0.76$ and $0.71$); the indented lines give rows 6--7 at $3\times10^4$ and $3\times10^6\,M_\odot$.}
    \label{tab:Rc_steps}
    \begin{tabular}{@{}lcc@{}}
    \hline\hline
     & $35+30$ & $70+60$ \\ \hline
    1. Gaussian $C$, $\mu_{\rm rel}=1$ & $0.601$ & $0.601$ \\
    2. $|C|$ only, $\mu_{\rm rel}=1$ & $0.551$ & $0.667$ \\
    3. Complex $C$, $\mu_{\rm rel}=1$ & $0.623$ & $0.636$ \\
    4. Complex $C$, fold's $\mu_{\rm rel}$ & $0.658$ & $0.670$ \\
    5. + peak counter & $0.663$ & $0.672$ \\
    6. + diffraction (full filter) & $0.669$ & $0.679$ \\
    \quad at $3\times10^4$, $3\times10^6\,M_\odot$ & $0.687$, $0.655$ & $0.696$, $0.666$ \\
    7. Row 6 with TA & $0.638$ & $0.649$ \\
    \quad at $3\times10^4$, $3\times10^6\,M_\odot$ & $0.641$, $0.637$ & $0.654$, $0.648$ \\ \hline\hline
    \end{tabular}
\end{table}

Equating Eq.~\eqref{eq:Dtd_fold} with $\Delta t_f=R\,\tau_c$ gives the width of the source-plane region inside the fold caustic in which a detector sees a single merged response, $|\tilde y_2|<|\tilde y_{2,c}|$, with
\begin{equation}
    |\tilde y_{2,c}|=\rho_c^{1/3}\left(\frac{3R\tau_c}{4t_M}\right)^{2/3}\simeq26\,\rho_c^{1/3}\left(\frac{M_{Lz}}{M_\odot}\right)^{-2/3}
    \label{eq:y2c}
\end{equation}
for $R=R_c\simeq0.67$ and $\tau_c=5.233$\,ms, where Eq.~\eqref{tM} was used for $t_M$. The region shrinks as $M_{Lz}^{-2/3}$ and grows as $\tau_c^{2/3}$: for a $70+60\,M_\odot$ source ($\tau_c=9.57$\,ms) it is about $1.5$ times wider. Equation~\eqref{eq:y2c} uses the fold expansion and holds for $|\tilde y_{2,c}|$ small compared with the size of the caustic.

\subsection{The analytic threshold for equal images}
\label{subsec:Rc_criterion}

\begin{figure}[!tb]
    \centering
    \includegraphics[width=\columnwidth]{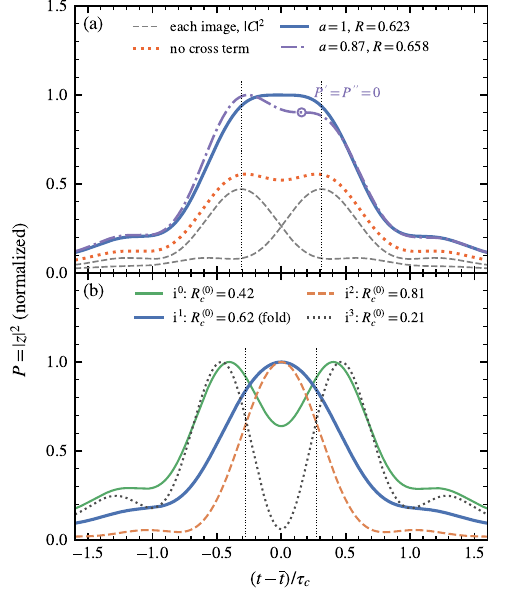}
    \caption{The mechanism of the two-peak threshold, for the two-image model of Eq.~\eqref{eq:two_image_z} ($35+30\,M_\odot$, O4, noise-free). (a) Sparrow's criterion: two equal images at $R=0.623$ give a flat top (solid); without the cross term of Eq.~\eqref{eq:quadrature} the same pair would already show two peaks (dotted); dashed: each image alone. Dash-dotted: the fold's relative magnification $\mu_{\rm rel}=0.76$ at $R=0.658$, where the second maximum is born off the midpoint ($P'=P''=0$, circle). (b) Role of the Morse phase: $|z|^2$ for equal images at $R=0.55$ for relative Morse factors $\ii^{\Delta n}$, with the threshold $R_c^{(0)}$ of each; for $\Delta n=3$ the images cancel at the midpoint and the maxima do not mark the images. Vertical lines: arrival times of the two images.}
    \label{fig:mechanism}
\end{figure}

We first treat two images of equal magnification, which set the scale of the threshold, and then the unequal images of the fold pair, the full matched filter and noise (Sec.~\ref{subsec:Rc_unequal}). Since the matched filter is linear, its output for the fold pair alone is the sum of two copies of the autocorrelation of Eq.~\eqref{eq:autocorr}, one per image; the second is delayed by $\Delta t_f$, scaled by the amplitude ratio $\sqrt{\mu_{\rm rel}}$ (Sec.~\ref{sec:lensing}) and shifted by the relative Morse phase $\pi/2$ of Eq.~\eqref{F_GO}:
\begin{equation}
    z(t)\propto C(t)+\ii\,\sqrt{\mu_{\rm rel}}\,C(t-\Delta t_f),
    \label{eq:two_image_z}
\end{equation}
a special case of the two-image expression of Refs.~\cite{wadekar26, roy26}. Because $C$ is complex, $C=|C|e^{\ii\varphi}$, the images do not simply add in power:
\begin{align}
    |z|^2={}&|C(t)|^2+\mu_{\rm rel}|C(t-\Delta t_f)|^2\notag\\
    &+2\sqrt{\mu_{\rm rel}}\,|C(t)|\,|C(t-\Delta t_f)|\notag\\
    &\quad\times\sin[\varphi(t)-\varphi(t-\Delta t_f)],
    \label{eq:quadrature}
\end{align}
and the cross term shifts the threshold [Fig.~\ref{fig:mechanism}(a)].

For equal images, $\mu_{\rm rel}=1$, the power $P(t)=|z|^2$ is symmetric about the midpoint between the images, and the single peak splits when its curvature there changes sign, $P''=0$. This is Sparrow's criterion of optics~\cite{sparrow16}, the separation at which the summed profile of two point sources of equal brightness has zero curvature at the midpoint. The Rayleigh criterion, which puts one image on the first zero of the other's point-spread function, has no counterpart: $|C|$ has no zero, only a minimum, $|C|=0.41$ at $0.69\,\tau_c$. For unequal images the symmetry is lost, and the second maximum appears off the midpoint, on the side of the fainter saddle (Sec.~\ref{subsec:Rc_unequal}).

Applied to Eq.~\eqref{eq:quadrature}, this criterion gives the equal-image threshold $R_c^{(0)}$. To see what sets its value, we write $C$ in modulus--phase form,
\begin{equation}
    C(\tau)=e^{\ell(\tau)+\ii\varphi(\tau)},\qquad \ell=\ln|C|,\quad \varphi=\arg C ,
    \label{eq:C_modphase}
\end{equation}
where the log-envelope $\ell$ is even in $\tau$ and the phase $\varphi$ is odd [Appendix~\ref{app:Rc}, Eqs.~\eqref{eq:lnC_cumulants} and~\eqref{eq:ell_phi_series}]. Both are set by the shape of $W$, the whitened spectrum of Eq.~\eqref{eq:autocorr}. $|C|=e^\ell$ is the envelope of $C$, of full width at half maximum $\tau_c$, and $\varphi$ the phase of a carrier that oscillates within it. To lowest order in their cumulant expansion [Eq.~\eqref{eq:ell_phi_series}], $\ell\simeq-2\pi^2\sigma_f^2\tau^2$ and $\varphi\simeq2\pi\bar f\tau$: the envelope width is set by the bandwidth $\sigma_f$ of $W$, and the carrier by its mean frequency $\bar f$. The curvature of the phase, $\varphi''$, comes from the skewness of $W$, i.e.\ from the chirp. The condition $P''=0$ then reads
\begin{equation}
    (1+\sin2\varphi)\,\ell''+2\ell'^2+\varphi''\cos2\varphi=0 ,
    \label{eq:Rc_local}
\end{equation}
with $\ell$, $\varphi$ and their derivatives evaluated at $\tau=\Delta t_f/2$, the distance from the midpoint to each image. Its solution for $R$, with $\Delta t_f=R\,\tau_c$, is $R_c^{(0)}$. The first term is the curvature of the envelope of each image, weighted by their interference at the midpoint, $1+\sin2\varphi$ [Eq.~\eqref{eq:P0_equal}], and holds the single peak; the second, the slopes of the two envelopes, digs the dip; the third is the curvature of the phase. For the complex $C$ of our source its solution, $R_c^{(0)}=0.623$ ($0.636$ for $70+60\,M_\odot$), agrees with the threshold found numerically for the two-image model (row~3 of Table~\ref{tab:Rc_steps}).

A Gaussian envelope and a linear phase make the role of each term explicit. For an envelope of FWHM $\tau_c$, $\ell=-4\ln2\,(\tau/\tau_c)^2$, and a linear phase, $\varphi=2\pi\bar f\tau$, has $\varphi''=0$. Equation~\eqref{eq:Rc_local} then reduces to $1+\sin2\varphi=16\ln2\,(t_0/\tau_c)^2$, and with $t_0=R_c^{(0)}\tau_c/2$,
\begin{equation}
    \big(R_c^{(0)}\big)^2=\frac{1+\sin(2\pi\bar f\tau_cR_c^{(0)})}{4\ln2} .
    \label{eq:Rc_gauss}
\end{equation}
The numerator is the interference at the midpoint, the denominator the width of the envelope. Without a carrier, $R_c^{(0)}=1/(2\sqrt{\ln2})=0.601$: the Morse phase puts the images in quadrature, and they add like incoherent sources (row~1 of Table~\ref{tab:Rc_steps}). When the carrier brings them into phase at the midpoint, $R_c^{(0)}$ reaches its maximum, $1/\sqrt{2\ln2}=0.849$; for a narrow band it tends to $3/(4\bar f\tau_c)$, when the carrier puts them in antiphase. Chirps lie between these limits ($\bar f\tau_c=0.55$ and $0.75$ for our sources), and no simpler picture gives their threshold: the Gaussian is close to row~3 only by coincidence, the actual $|C|$ of the source without its phase is off in opposite directions for the two sources (row~2), and without the curvature of the phase Eq.~\eqref{eq:Rc_local} gives $0.683$ instead of $0.623$.

For any pair of images, with delay $\Delta t$, relative Morse factor $\ii^{\Delta n}$ ($\Delta n=1$ for the fold) and $R=\Delta t/\tau_c$, Eq.~\eqref{eq:quadrature} at the midpoint between equal images reads $|z|^2=2|C|^2[1+\cos(2\varphi-\Delta n\,\pi/2)]$, with $\varphi=\arg C(\Delta t/2)$ [Eq.~\eqref{eq:P0_equal}]. Since $2\varphi\simeq2\pi\bar f\Delta t$, the images are in phase there, and the interference fills the dip, at $R\simeq0$, $0.45$ and $0.9$ for $\Delta n=0$, $1$ and $2$. The two peaks split in the same order, at $R_c^{(0)}\simeq0.42$, $0.62$ and $0.81$ [Fig.~\ref{fig:mechanism}(b)], values found numerically in the two-image model. For $\Delta n=0$ the curvature of the phase also helps. A minimum and a maximum, in antiphase at zero delay, thus split last: the opposite of coherent optics, where the amplitude response is real, images in phase are the hardest to resolve and images in opposition always show a dip. For $\Delta n=3$ the images are already in antiphase at $R\simeq0.45$ and cut one peak in two at $R_c^{(0)}\simeq0.21$, so the two maxima no longer mark the images. The value $R_c\simeq0.65$--$0.70$ is thus specific to a pair of opposite parity, as at a fold.

In frequency, Eq.~\eqref{eq:Rc_local} takes an exact and compact form. For equal images, $z$, as a function of the time from the midpoint, is, up to the constant phase $e^{\ii\pi/4}$, the Fourier transform of $W$ multiplied by the real interference fringe of the pair, $2\cos(\pi f\Delta t_f-\pi/4)$ [Eq.~\eqref{eq:z_freq}]. The moments $M_k$ of this lensed spectrum fix the derivatives of $z$ at the midpoint, and $P''(0)\propto M_1^2-M_0M_2$ [Eq.~\eqref{eq:P2_freq}], so the second peak appears when
\begin{equation}
    M_0M_2=M_1^2,\qquad M_k=\int f^k\,W(f)\cos\!\left(\pi f\Delta t_f-\tfrac{\pi}{4}\right)df ,
    \label{eq:Rc_freq}
\end{equation}
i.e.\ when the frequency variance of the lensed spectrum, $M_2/M_0-(M_1/M_0)^2$, vanishes. For $W$ alone, which is positive, the variance cannot vanish and a single peak survives. With the fringe it can vanish and change sign, because the fringe becomes negative above $f=3/(4\Delta t_f)$, and two peaks appear once this negative lobe carries enough of the signal. The threshold thus depends on where $W$ lies relative to the fringe, i.e.\ on the source. Equation~\eqref{eq:Rc_freq} reproduces row~3 of Table~\ref{tab:Rc_steps}. Like Eq.~\eqref{eq:Rc_local} it is exact, and it is the practical form, since it needs only three integrals of the whitened spectrum (Appendix~\ref{app:Rc}).

This dependence is strong. In units of the FWHM $\tau_c$, Eq.~\eqref{eq:Rc_freq} gives $R_c^{(0)}=0.14$, $0.20$, $0.31$, $0.62$, $0.66$, $0.64$, $0.56$ and $0.45$ for $8+8$, $15+12$, $25+20$, $35+30$, $50+40$, $70+60$, $100+90$ and $150+130\,M_\odot$ (O4 curve, aligned spins $0.3$ and $0.2$). For light, inspiral-dominated sources the whitened spectrum has a long high-frequency tail, $|C|$ has a sharp core on broad wings, and the FWHM, set by the wings, overstates the resolution. For heavy, merger-dominated sources $W$ is narrow and nearly symmetric, $\bar f\tau_c$ approaches or exceeds one, and the carrier makes the images partly cancel at the midpoint, so that the split comes earlier; there the Gaussian form, Eq.~\eqref{eq:Rc_gauss}, is accurate ($0.442$ against $0.451$ from Eq.~\eqref{eq:Rc_freq} for $150+130\,M_\odot$). Our two sources lie on the flat part of this range, between the two regimes. The threshold is therefore not a universal number in units of $\tau_c$, but it follows for any source from Eq.~\eqref{eq:Rc_freq}, with the shift for unequal images of Sec.~\ref{subsec:Rc_unequal}. For the heaviest source of the list above, $150+130\,M_\odot$, the pair can merge again at a longer delay. One carrier period later the two images are again in phase at the midpoint, and because $\tau_c$ is longer than that period, they still overlap enough to fill the dip. It splits at $12$\,ms, as Eq.~\eqref{eq:Rc_freq} gives, and is a single peak again for delays between $23$ and $27$\,ms. The same re-merging explains the narrow range of delays in which the signal-consistency tests of Ref.~\cite{chan-li26} find heavier lensed binaries consistent with unlensed ones.

In optical terms, $C$ is the complex degree of temporal coherence of the signal as seen by the detector~\cite{mandel-wolf95}, $\tau_c$ its coherence time, and $R$ the delay of the pair in coherence times. The cross term of the two images is weighted by $C(\Delta t_f)$: for $R\ll1$ the pair acts as a single diffraction-shaped waveform, and for $R\gg1$ the cross term vanishes and the squared SNRs of the images add, which gives the GO limit of Eq.~\eqref{eq:match_GO}. The fold pair splits in between, while still partially coherent ($|C(\Delta t_f)|=0.42$ at $R_c^{(0)}$), which is why the phase of $C$ and the Morse phase matter.

In terms of the characteristic frequency of the pair, $f_w=1/(4\Delta t_f)$ [Eq.~\eqref{eq:f_dc}], the threshold found numerically has a simple reading. The matched-filtered chirp is a pulse of about one cycle, so its bandwidth, $\sigma_f=75$\,Hz, is comparable to its mean frequency, and $\tau_c\sigma_f\simeq0.4$ for both sources. At the threshold of the full filter (row~6 of Table~\ref{tab:Rc_steps}), $f_w=0.95\,\sigma_f$ ($1.04\,\sigma_f$ for $70+60\,M_\odot$): the fold pair becomes resolvable when its characteristic frequency falls to the bandwidth of the signal, shortly after the images come into phase at the midpoint, at $f_w=\bar f$, and just where, as stated in Sec.~\ref{sec:introduction}, diffraction by the lens ceases to matter. For light, whose coherence time is many orders of magnitude shorter than any lensing delay, lensed images add in intensity, and diffraction by the lens is observable only for coherent sources recorded with their phase, as in femtolensing~\cite{gould92} or for pulsars and fast radio bursts~\cite{jow20,kader22}.

\subsection{The threshold of the fold pair, and noise}
\label{subsec:Rc_unequal}

\begin{figure}[!t]
    \centering
    \includegraphics[width=\columnwidth]{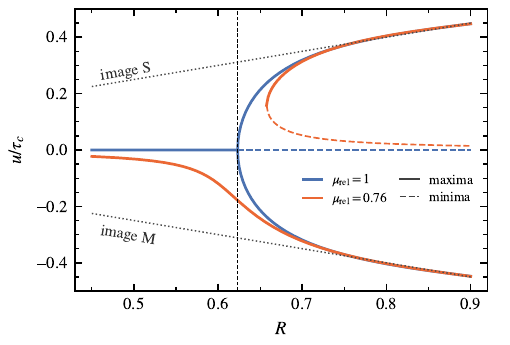}
    \caption{Pitchfork bifurcation ($35+30\,M_\odot$, two-image model, noise-free). Positions of the maxima (solid) and minima (dashed) of $|z|^2$ against $R$; $u$ is the time from the midpoint between the images, positive towards the saddle. Equal images (blue): the peak splits symmetrically at $R_c^{(0)}=0.623$ (vertical dashed line). The fold's $\mu_{\rm rel}=0.76$ (orange): the pitchfork is imperfect, and the second peak and the dip are born together, off the midpoint and on the side of the saddle, at a saddle-node point. Dotted: arrival times of the images, M (minimum) and S (saddle), at $u=\mp R/2$, i.e.\ shifted by $R/2$ from the time axis of Fig.~\ref{fig:three_panels}, whose origin is the arrival of the minimum.}
    \label{fig:Rc_pitchfork}
\end{figure}

Figure~\ref{fig:Rc_pitchfork} shows how the extrema of $P$ move with $R$. For equal images the single peak splits symmetrically at $R_c^{(0)}$ in a supercritical pitchfork bifurcation~\cite{poston78}: the midpoint turns from a maximum into a minimum, and two maxima move out on either side. The splitting relies on the symmetry of equal images about the midpoint and is not structurally stable, since any asymmetry breaks it. For $\mu_{\rm rel}<1$ the main peak moves continuously towards the more magnified minimum, and the second peak and the dip that separates it from the main one are born together at a saddle-node (fold) point of $P$, where a maximum and a minimum appear together and $P'=P''=0$: an imperfect pitchfork. This generalises Sparrow's criterion to unequal brightness~\cite{asakura74}. Together, $R$ and the asymmetry of the two images,
\begin{equation}
  r=\frac{\sqrt{|\mu_M|}-\sqrt{|\mu_S|}}{\sqrt{|\mu_M|}+\sqrt{|\mu_S|}}=\frac{1-\sqrt{\mu_{\rm rel}}}{1+\sqrt{\mu_{\rm rel}}},
  \label{eq:r_asym}
\end{equation}
unfold a cusp catastrophe~\cite{berry80iv}. In their plane the saddle-node points lie on a curve with a cusp at $(R_c^{(0)},0)$, and for an asymmetry $r$ the pair has two peaks only beyond it, at $R>R_c(r)$. These are the fold and cusp catastrophes that classify the caustics of the lens itself~\cite{petters-01}, here acting on the peaks of the matched-filter output rather than on the images. Near the tip of the cusp its shape is universal,
\begin{equation}
    R_c-R_c^{(0)}\simeq K\,r^{2/3},\qquad u_*\simeq k\,r^{1/3}\,\tau_c ,
    \label{eq:Rc_cusp}
\end{equation}
where $u_*$ is the distance from the midpoint at which the second peak appears. The exponents $2/3$ and $1/3$ are those of any cusp; only the coefficients depend on the source. Both follow from derivatives of $C$ at $\Delta t_f/2$ [Appendix~\ref{app:Rc}, Eq.~\eqref{eq:K_k}], with no fit: $K=0.222$ and $k=0.386$ ($0.199$ and $0.510$ for $70+60\,M_\odot$). Equation~\eqref{eq:Rc_cusp} becomes exact as $r\to0$, and the next correction is $\propto r^{4/3}$ (Fig.~\ref{fig:Rc_cusp_law}, Appendix~\ref{app:Rc}). For the fold pair at $M_{Lz}=3\times10^5\,M_\odot$, $\mu_{\rm rel}=0.76$, it gives $R_c=0.661$, or $0.658$ with the next term (whose coefficient is fitted to the exact solutions, Appendix~\ref{app:Rc}), against $0.658$ found numerically in row~4 of Table~\ref{tab:Rc_steps}, and $u_*=0.158\,\tau_c$, against $0.157\,\tau_c$ from the exact solution of $P'=P''=0$. The same happens for two unequally bright points in optics: the limit grows as the fainter point dims, and the dip moves towards it~\cite{asakura74}.

The lens mass enters only through the asymmetry. Near the fold $r\propto|\tilde y_2|^{1/2}$ and $\Delta t_f\propto t_M|\tilde y_2|^{3/2}$ [Eqs.~\eqref{eq:DT_fold} and~\eqref{eq:Dtd_fold}], so at the threshold, $\Delta t_f=R_c\tau_c$, the asymmetry is $r\propto(R_c\tau_c/t_M)^{1/3}\propto M_{Lz}^{-1/3}$: the heavier the lens, the closer to the caustic the source must be for the same delay, and the more equal the images. Equation~\eqref{eq:Rc_cusp} then gives $R_c-R_c^{(0)}\propto M_{Lz}^{-2/9}$. This is why $R_c$ depends so weakly on the lens mass: three decades in $M_{Lz}$ move it by only $0.03$ (row~6 of Table~\ref{tab:Rc_steps}). In the two-image model each decade multiplies the shift $R_c-R_c^{(0)}$ by $0.64$ and $0.62$ ($0.69$ and $0.64$ for $70+60\,M_\odot$), tending to $10^{-2/9}=0.60$ as $r$ decreases; the excess comes from the next term, $\propto r^{4/3}$.

Rows 5--7 of Table~\ref{tab:Rc_steps} lead from the two-image model to the full matched filter. The peak counter of Sec.~\ref{subsec:Rc}, which uses the 4096\,Hz samples and ignores the shallowest dips, raises $R_c$ by a few thousandths (row~5), and diffraction, the UA instead of two GO images, by a few more (row~6); images 1--3 change it by less than $0.001$. With TA instead of the UA, whose images have equal amplitude, the full filter splits earlier, by $0.02$--$0.05$ in $R$, the more so for lighter lenses (row~7). The heavier source follows the same steps, about $0.01$ higher. Its threshold delay is almost twice as long ($6.5$ against $3.5$\,ms), because its whitened band is narrower and $\tau_c$ longer ($9.6$ against $5.2$\,ms), so in units of $\tau_c$ the two sources split at nearly the same $R$. The threshold is therefore not an empirical number but it follows from the complex autocorrelation of the source, the Morse phase and the amplitude ratio of the fold pair, and each of the three matters.

\begin{figure}[!tb]
    \centering
    \includegraphics[width=\columnwidth]{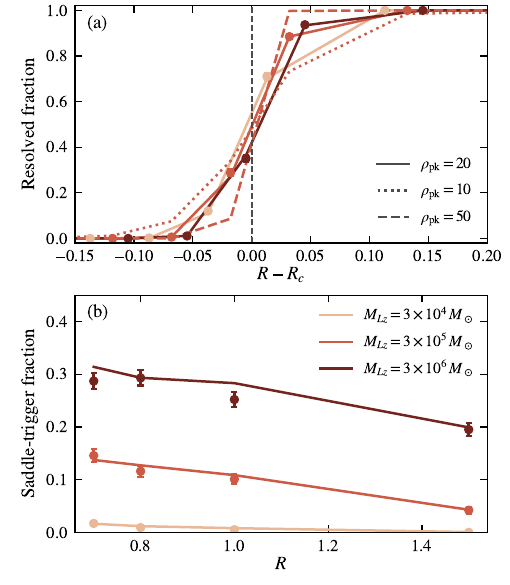}
    \caption{The two-peak boundary in noise (full lensed signal, O4 noise). Lines: $10^4$ realizations per point, drawn as noise SNR series added to the noise-free series; points: $10^3$ full-pipeline runs, each with its own noise, with binomial errors, which agree with the lines within $2\sigma$ in all but one of $90$ cells for the resolved fraction, and to within $0.03$ for the saddle fraction. (a) Fraction of realizations in which the fold pair is resolved, against $R-R_c$, with $R_c$ the noise-free threshold of each lens mass: $\rho_{\rm pk}=20$ for three lens masses (colours as in b), and $\rho_{\rm pk}=10$ and $50$ for $M_{Lz}=3\times10^5\,M_\odot$. (b) Among resolved realizations with the trigger in the fold window, the fraction in which the saddle's peak is the highest ($\rho_{\rm pk}=20$, $R\ge0.7$).}
    \label{fig:noise_Rc}
\end{figure}

To test whether the boundary survives noise, we add Gaussian noise coloured by the O4 curve to the full lensed signal, scaled so that the noise-free $|z|$ peaks at $\rho_{\rm pk}$, and count a realization as resolved if $|z|$ has a maximum above half of its fold-window maximum within $0.5\,\tau_c$ of each fold image. In noise the threshold becomes a transition of finite width [Fig.~\ref{fig:noise_Rc}(a)]. Its $50\%$ point stays within $2\times10^{-3}$ of the noise-free $R_c$ at every SNR, whereas reliable resolution requires a larger separation, the more so at low SNR: the $90\%$ point lies $R_{90}-R_c\simeq0.72/\rho_{\rm pk}$ above it, to within $6\%$ for $\rho_{\rm pk}=10$--$50$ ($M_{Lz}=3\times10^5\,M_\odot$): noise does not move the threshold but blurs it, by an amount that scales as the timing precision of a single signal, $\propto1/\rho$~\cite{fairhurst09}. Measured from their own $R_c$, the three lens masses fall on one curve. Once the pair is resolved, noise often makes the fainter saddle peak the highest one, i.e.\ the trigger: at $\rho_{\rm pk}=20$ this happens in up to about a third of the resolved realizations for the heaviest lens, and more rarely for lighter ones [Fig.~\ref{fig:noise_Rc}(b)]. The fraction is this large because the height of each peak includes the tail of the other image's autocorrelation, so the ratio of the peak heights is closer to one than the amplitude ratio of the images ($0.90$--$0.96$ against $\sqrt{\mu_{\rm rel}}=0.83$--$0.87$ at $M_{Lz}=3\times10^5\,M_\odot$). The autocorrelation of the $70+60\,M_\odot$ source falls off faster, with $|C(\Delta t_f)|=0.30$ against $0.42$ at the equal-image threshold. Its peak heights therefore stay close to $\sqrt{\mu_{\rm rel}}$ and the saddle is the trigger less often, in at most $18\%$ of the resolved realizations (at $3\times10^6\,M_\odot$). Otherwise its transition is the same, centered on its own $R_c$ and narrowing with SNR. These statements concern the resolved fraction for a known fold window, in Gaussian noise, for two sources and one noise curve; they are not a detection-efficiency or false-alarm study.

\subsection{A ladder of scales}
\label{subsec:ladder}

``Resolved'' is used in the literature for several different things. Table~\ref{tab:ladder} orders the scales that appear for the fold pair, expressed in $R$ and, for our source, in time. They differ by more than an order of magnitude, and the two-peak threshold $R_c$ is the smallest of the matched-filter scales. In particular, the value of $R$ at which a geometric-optics doublet describes the signal better than the transitional approximation is not $R_c$ (Sec.~\ref{sec:models}), and the scale on which pipelines cluster triggers into separate events~\cite{relton22}, $0.1$--$1$\,s, is reached only by heavy lenses with the source far inside the caustic ($\Delta t_f>0.1$\,s at $8\%$ of the grid points of Fig.~\ref{fig:Mismatch_analysis}, all with $M_{Lz}\gtrsim2\times10^5\,M_\odot$, up to $5.9$\,s). Throughout the merged and transition regime, $\Delta t_f\simeq3.4$--$3.7$\,ms at $R_c$, a pipeline logs the fold pair as a single trigger.

\begin{table}[t]
    \centering
    \caption{Ladder of scales for the fold pair ($35+30\,M_\odot$, O4 curve, $\tau_c=5.233$\,ms; time is $R\tau_c$). $R_x$ depends on the lens mass (Sec.~\ref{subsec:crossover}); the clustering scale is reached only for heavy lenses far inside the caustic.}
    \label{tab:ladder}
    \begin{tabular*}{\columnwidth}{@{}l@{\extracolsep{\fill}}ll@{}}
    \hline\hline
    Scale & $R$ & Time \\ \hline
    Two SNR peaks & $R_c\simeq0.65$--$0.70$ & $3.4$--$3.7$\,ms \\
    Doublet better than TA & $R_x\simeq0.51$--$1.65$ & $2.7$--$8.6$\,ms \\
    FWHM of $C$ & $1$ & $5.23$\,ms \\
    Images a pair in the band & $\simeq2.4$ & $12.5$\,ms \\
    Separate pipeline triggers & $\sim20$--$200$ & $0.1$--$1$\,s \\
    \hline\hline
    \end{tabular*}
\end{table}

\subsection{What an unlensed analysis sees}
\label{subsec:unlensed}

\begin{figure}[t]
    \centering
    \includegraphics[width=\columnwidth]{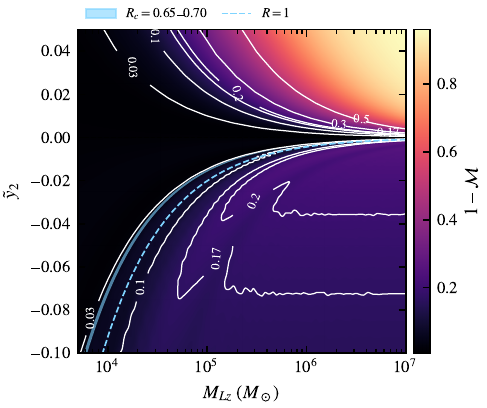}
    \caption{Mismatch $1-\mathcal M$ between the fold pair alone, Eq.~\eqref{eq:F_UA}, and the best-fitting template of the search bank of Sec.~\ref{subsec:unlensed}, over the grid of Fig.~\ref{fig:Mismatch_analysis}. The white lines correspond to the mismatch contours. Inside the caustic, in blue: the two-peak threshold $R_c=0.65$--$0.70$ (band) and $R=1$ (dashed). Outside the caustic ($\tilde y_2>0$) the fold pair is evanescent and weak.}
    \label{fig:Mismatch_best_fit}
\end{figure}

\begin{figure}[t]
    \centering
    \includegraphics[width=\columnwidth]{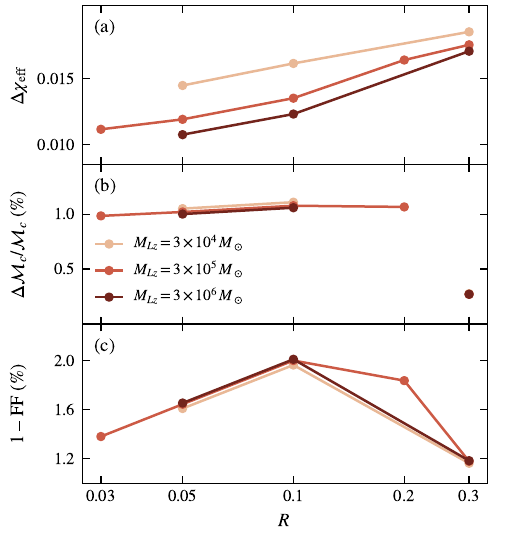}
    \caption{Bias of the best unlensed fit to the merged fold pair, against $R$ ($35+30\,M_\odot$, O4 curve, noise-free): (a) $\Delta\chi_{\rm eff}$, (b) $\Delta\mathcal M_c/\mathcal M_c$, (c) loss of SNR, $1-\mathrm{FF}$. Colours: lens mass. At $R=0.3$ the best fit is another local maximum of the likelihood, with the two spins swapped, so in (b) it is not joined to the other points.}
    \label{fig:R3}
\end{figure}

Figure~\ref{fig:Mismatch_analysis} used the unlensed waveform of the true source, with only time and phase free. A search or a fit also varies the source parameters. Deep in the merged regime, $R\le0.3$, this changes little. The template of highest SNR in a bank of $22\,677$ aligned-spin \texttt{IMRPhenomD} templates, placed stochastically with PyCBC~\cite{Harry09,usman16} over component masses $10$--$100\,M_\odot$ and spins $|\chi_{iz}|\le0.99$, loses at most $3\%$ of the SNR, a loss that rises to $4$--$11\%$ for $R_c<R<1$ (Fig.~\ref{fig:Mismatch_best_fit}). Up to $R=0.2$ the bank also selects the same template as for the unlensed source. A continuous fit of the source parameters recovers $98$--$99\%$ of the SNR (its fitting factor, $\mathrm{FF}$, the match of Eq.~\eqref{eq:mismatch} maximized also over the source parameters), hardly more than the source waveform itself, with the chirp mass and $\chi_{\rm eff}$ overestimated by about $1\%$ and by $0.01$--$0.02$, respectively, the same for every lens mass at fixed $R$ (Fig.~\ref{fig:R3}). These small shifts follow the usual degeneracy between $\mathcal M_c$ and $\chi_{\rm eff}$~\cite{baird13}, so they cost almost no SNR; as for unlensed signals, the individual spins are not recovered~\cite{purrer16}. At $R=0.3$ the fit moves to another solution [Fig.~\ref{fig:R3}(b)]. As for any lensed signal, the magnification itself is absorbed by the distance~\cite{dai17}, which our fits do not address, since the fitting factor is normalised in amplitude.

Such a pair therefore reaches a standard search as an ordinary event, and its source parameters do not reveal the lensing unless the event is loud. Whether a shift matters depends on the statistical error, which shrinks as the SNR grows. To estimate it, we repeat the fit with the chirp mass, or $\chi_{\rm eff}$, held at its true value, which gives a fitting factor $\mathrm{FF}_0$. The shift is significant at $1\sigma$ when freeing that parameter improves the fit by more than the noise allows, $\rho^2(\mathrm{FF}^2-\mathrm{FF}_0^2)>1$. The noise-free fits do not depend on $\rho$, so this gives directly the SNR above which each shift matters: $\rho\approx40$ for the chirp mass and $60$--$100$ for $\chi_{\rm eff}$, which few current detections reach. What an unlensed analysis misses is the lensing itself, which shows only when a lensed model is compared with the unlensed one, as we do in Sec.~\ref{subsec:preference}. The pair can, however, be down-ranked, because the two-image interference also degrades signal-consistency tests. The two-image template restores them ~\cite{chan-seo-25,chan-li26,wadekar26, roy26}. We quantify this in Sec.~\ref{subsec:chisq}.
\section{Waveform models for the fold pair}
\label{sec:models}

On both sides of the two-peak threshold the choice of waveform model matters. We compare three approximate descriptions of the fold pair with the full UA, and ask where each is accurate and which fits the data better.

\subsection{Waveform families}
\label{subsec:families}

We use four descriptions of the fold pair, labelled by the subscripts used below:
\begin{list}{}{\setlength{\itemsep}{0pt}\setlength{\parsep}{0pt}\setlength{\topsep}{3pt}\setlength{\partopsep}{0pt}\setlength{\labelwidth}{1.4em}\setlength{\labelsep}{0.6em}\setlength{\leftmargin}{2em}}
\item[UL] the unlensed template;
\item[MD] the Morse doublet, the geometric-optics sum of the two fold images with their physical delay $\Delta t_f$, amplitudes $|\mu_{M,S}|^{1/2}$ and relative Morse phase $\pi/2$, with two free parameters (the delay and $\mu_{\rm rel}$) when fitted, Eq.~\eqref{eq:F_doublet};
\item[TA] the transitional approximation, Eq.~\eqref{eq:TA_w}, which describes the pair as a single caustic response and has one free parameter, which scales the argument of the Airy function;
\item[UA] the Uniform Approximation of the fold pair, $F_{\rm UA}$ of Sec.~\ref{sec:lensing}, the reference with which the other three are compared.
\end{list}
\noindent TA is not a one-image model. For large argument $\mathrm{Ai}(-x)\propto x^{-1/4}\sin(\tfrac23x^{3/2}+\tfrac\pi4)$ is a sum of two complex exponentials, so for well separated images TA reduces to a doublet with the correct delay and Morse phase but with \textit{equal} amplitudes.
We compare each model with the UA through the match of Eq.~\eqref{eq:mismatch}, at two levels of freedom. Time, phase and amplitude are always maximized, since they are free in any analysis and do not describe the shape of the signal. At the first level everything else is fixed at the value of the simulated event: the source (masses and spins) and the lens parameters of the template, $s$ for TA, from the true $M_{Lz}$ and $\tilde y_2$, and $\Delta t_f$ and $\mu_{\rm rel}$ for MD. This match at the physical parameters measures the error of the approximation itself. A template with free parameters, in contrast, can partly hide its error by shifting them, as the unlensed template does (Sec.~\ref{subsec:unlensed}). At the second, the lens and source parameters are free as well. This source-free fitting factor, the match maximized over all template parameters, is what a search with free two-image parameters finds~\cite{wadekar26}, but a high value can come from biased parameters. Unless stated otherwise, matches below are at the physical parameters, computed directly in the frequency domain; through the full pipeline (injection, segment, taper) they agree to $8\times10^{-5}$, except for TA at $R\gtrsim20$ (Sec.~\ref{subsec:TAerror}), where its mismatch exceeds $0.1$ and the two methods find different best alignments.

\subsection{Where the doublet overtakes TA}
\label{subsec:crossover}

\begin{figure}[t]
    \centering
    \includegraphics[width=0.9\columnwidth]{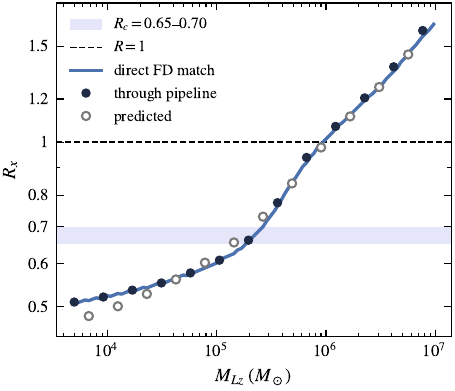}
    \caption{Value of $R$ at which the Morse doublet becomes a better description of the UA fold pair than TA, against $M_{Lz}$. Line: physical parameters (direct frequency-domain (FD) match, bisected to $1\%$ in $R$); dots: the same through the pipeline; open circles: predicted
from TA's second-order error, Eq.~\eqref{eq:TA_error} (Sec.~\ref{subsec:TAerror}). Shaded band: $R_c=0.65$--$0.70$; dashed line: $R=1$.}
    \label{fig:R4}
\end{figure}

At small $R$ the UA signal is closer to TA, and at large $R$ it is closer to the doublet. The value $R_x$ at which the two matches are equal rises monotonically with the lens mass (Fig.~\ref{fig:R4}), from $0.51$ at $M_{Lz}=5\times10^3\,M_\odot$ to $1.65$ at $9.6\times10^6\,M_\odot$ over the $100$ lens masses of the fine grid. It equals $1$ only near $M_{Lz}\simeq9\times10^5\,M_\odot$, so a fixed rule such as ``TA below $R=1$, doublet above'' misassigns every configuration with $R$ between $R_x$ and $1$, although on the coarse grid these configurations are only $2.3\%$ of the points. The crossover crosses the band of $R_c$ at $M_{Lz}\simeq(1.8$--$2.7)\times10^5\,M_\odot$.
With source-free fits, or with only the lens parameters fitted as a check, the crossover changes by up to about $0.2$ in $R$.
Peak morphology therefore does not select the waveform model: for lighter lenses the doublet describes the signal better than TA before the SNR series has split into two peaks, and for heavier lenses TA remains better after it has.

\subsection{Why TA's error shrinks with the lens mass}
\label{subsec:TAerror}

\begin{figure}[t]
    \centering
    \includegraphics[width=\columnwidth]{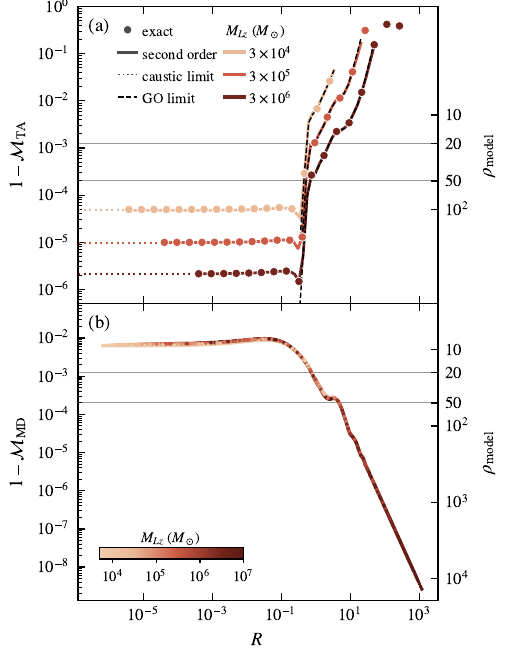}
    \caption{(a) Mismatch of TA against the UA at the physical parameters: exact, Eq.~\eqref{eq:mismatch} (points), and the second-order prediction of Eq.~\eqref{eq:TA_error} with nothing fitted (lines), at three lens masses ($3\times10^4$, $3\times10^5$ and $3\times10^6\,M_\odot$, colours as in Figs.~\ref{fig:noise_Rc} and~\ref{fig:FF}); dotted: caustic limit, the asymptote for $R\to0$; dashed: GO limit $r^2H$. (b) Mismatch of the Morse doublet at every grid point, coloured by lens mass: the points of all lens masses fall on one curve.
    Right axes: $\rho_{\rm model}=1/\sqrt{1-\mathcal M^2}$, the largest SNR at which the model is accurate (Sec.~\ref{subsec:preference}); grey lines: $\rho_{\rm model}=20$ and $50$, the SNRs of Fig.~\ref{fig:accuracy_maps}.}
    \label{fig:R5}
\end{figure}

The mass dependence of $R_x$ can be predicted. With $\delta=h_{\rm UA}-h_{\rm TA}$ small (TA is given the UA's own prefactor, which does not change its match), the mismatch of TA with the UA at the physical parameters is, to second order in $\delta$~\cite{lindblom08},
\begin{equation}
    1-\mathcal M_{\rm TA}\simeq\frac{\|P_\perp\delta\|^2}{2\,\|h_{\rm TA}\|^2},
    \label{eq:TA_error}
\end{equation}
where $\|\cdot\|$ is the norm of the inner product of Eq.~\eqref{eq:snr}. A small change of the amplitude, phase and arrival time of TA moves it along $h_{\rm TA}$, $\ii h_{\rm TA}$ and $2\pi\ii f h_{\rm TA}$, respectively, so maximizing the match over them absorbs the part of $\delta$ along these three directions; $P_\perp$ is the projection orthogonal to them, which keeps the part of $\delta$ that costs match.
TA keeps the $\mathrm{Ai}$ term of the UA [Eq.~\eqref{eq:F_UA}], weighted by the sum of the image amplitudes, and drops the $\mathrm{Ai}'$ term, weighted by their difference. Relative to the kept term, the dropped one is
\begin{equation}
    \varepsilon=\ii\,r\,(w\tau)^{-1/3}\,\frac{\mathrm{Ai}'(x)}{\mathrm{Ai}(x)},
    \label{eq:E2}
\end{equation}
with $x=-(w\tau)^{2/3}$ and $r$ the asymmetry of Eq.~\eqref{eq:r_asym}. TA thus treats the two images as equally magnified, as the fold expansion, Eq.~\eqref{eq:fold_expansion}, does~\cite{keeton05}, and its mismatch is $r^2$ times a factor with two limits [Fig.~\ref{fig:R5}(a)].
At the caustic $r\propto|\tilde y_2|^{1/2}$ and $\tau\propto|\tilde y_2|^{3/2}$ vanish, but $r\tau^{-1/3}$ stays finite, so $\varepsilon\to\ii\beta f^{-1/3}$ with $\beta\propto r\tau^{-1/3}t_M^{-1/3}$ real. Phase and time remove its constant and linear parts in $f$, and the mismatch tends to a plateau, $\beta^2/2$ times the noise-weighted residual of a straight-line fit to $f^{-1/3}$. This plateau is independent of $R$ and $\propto M_{Lz}^{-2/3}$ (dotted). For separated images the dropped term is the amplitude difference of two GO images, and the mismatch tends to $r^2H(\Delta t_f)$ (dashed), where $H=\|P_\perp q_1\|^2/2\|q_0\|^2$, with $q_0$ the equal-amplitude doublet and $q_1$ its part with opposite signs on the two images, rises from $0$ for coincident images to $1/2$ for separated ones. At fixed $R$, $H$ is fixed, so this limit depends on the lens mass, like $R_c$ (Sec.~\ref{subsec:Rc_unequal}), only through $r^2\propto(R/M_{Lz})^{2/3}$.
Both limits thus scale as $M_{Lz}^{-2/3}$, whereas the mismatch of MD depends on $R$ alone, because MD has the asymmetry of the images and lacks only their diffraction, which depends on $f\Delta t_f$ [Fig.~\ref{fig:R5}(b)]: it is about $1\%$ while the images are merged and falls steeply for $R\gtrsim1$. The crossover $R_x$ therefore grows with lens mass.

The prediction needs no fitting. Equation~\eqref{eq:TA_error} reproduces the exact mismatch, Eq.~\eqref{eq:mismatch} with $h_{\rm UA}$ as the signal and $h_{\rm TA}$ as the template, to within $2\%$ (median) at all $R$, underestimating it only at the caustic of the lightest lenses, and both limits agree with it where they apply. Equated to that of the doublet, it gives the bisected crossover to within $8\%$ at every lens mass (open circles in Fig.~\ref{fig:R4}). The validity of TA, and of the closed-form match built on it, Eq.~\eqref{eq:match_TA}, is therefore limited by the magnification difference of the two images, which TA ignores: TA describes the signal better than the doublet up to $R_x(M_{Lz})$, with a mismatch given by Eq.~\eqref{eq:TA_error}.

\subsection{Fit and accuracy of the lensed models}
\label{subsec:preference}

We now compare the models with two diagnostics, one for each level of freedom of Sec.~\ref{subsec:families}: which model fits the signal better, and whether a model is accurate. Whether a lensed signal would be identified as such in noise is a separate question, which we do not address here.

To see which model fits better, we use, for two models $A$ and $B$ (below, MD against TA, and the better of them against UL), the difference of their squared source-free fitting factors,
\begin{equation}
    \Delta_{A/B}=\mathrm{FF}_A^2-\mathrm{FF}_B^2 .
    \label{eq:dFF}
\end{equation}
For noise-free data, the part of the signal that the best template of a model cannot reproduce has $\mathrm{SNR}^2=(1-\mathrm{FF}^2)\rho^2$~\cite{cornish11}, with $\rho$ the optimal SNR of the fold pair alone, so $\tfrac12\rho^2\Delta_{A/B}$ is the difference of the maximum log-likelihoods of the two models. The sign of $\Delta_{A/B}$ says which model reproduces the signal better, independently of the SNR; it is not a Bayes factor or a calibrated measure of model preference.

\begin{figure}[t]
    \centering
    \includegraphics[width=\columnwidth]{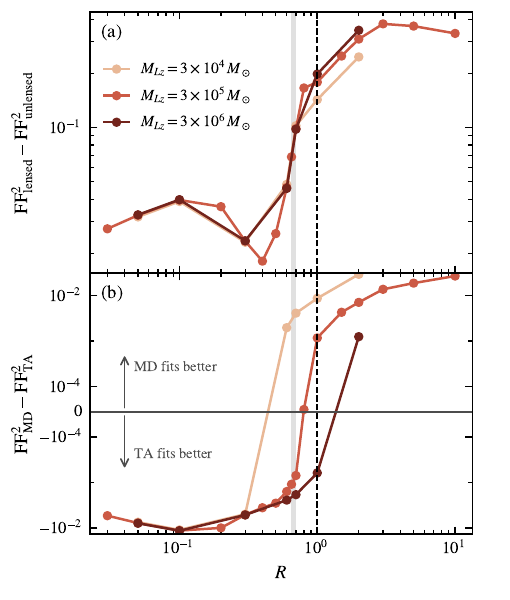}
    \caption{Fitting factors of the lensed models, from the source-free fits at three lens masses: (a) $\mathrm{FF}^2$ of the better lensed model (TA or doublet) minus that of the unlensed template; (b) $\mathrm{FF}^2$ of the Morse doublet minus that of TA (negative: TA fits better). Times $\rho^2/2$, each is the difference in maximum log-likelihood for noise-free data, so its sign does not depend on the SNR. Shaded band: $R_c=0.65$--$0.70$; dashed line: $R=1$.}
    \label{fig:FF}
\end{figure}

Whether a model is accurate follows from its match $\mathcal M$ at the physical parameters. The smallest model error over amplitude, phase and time is $\|\delta h\|^2=\rho^2(1-\mathcal M^2)$, and for TA it is, to leading order, the projected error of Eq.~\eqref{eq:TA_error}. The model is adequate if this error is below one~\cite{lindblom08}, i.e.\ if $\rho<\rho_{\rm model}=1/\sqrt{1-\mathcal M^2}$ (right axes of Fig.~\ref{fig:R5}). The criterion is sufficient, not necessary, and conservative, and it does not exclude a bias in the distance, phase or arrival time, which the optimisation absorbs.
The better lensed model fits better than the unlensed template at every $R$, as it must, since the doublet contains it. What matters is by how much [Fig.~\ref{fig:FF}(a)]. While the images are merged, $\mathrm{FF}_{\rm lensed}^2-\mathrm{FF}_{\rm unlensed}^2\simeq0.02$--$0.04$, smallest near $R\approx0.3$--$0.5$, where the unlensed template comes closest to the signal. From $R_c$ the difference rises steeply, to $0.15$--$0.4$ for $R\ge1$.

Deep in the merged regime, $R\lesssim0.3$, TA fits better than the doublet at all three lens masses [Fig.~\ref{fig:FF}(b)], with $\Delta_{\rm MD/{\rm TA}}\simeq-(0.5$--$1.1)\times10^{-2}$. The doublet fits better from $R\simeq0.49$, $0.80$ and $1.26$ at $M_{Lz}=3\times10^4$, $3\times10^5$ and $3\times10^6\,M_\odot$, close to the crossover $R_x$ at the physical parameters ($0.55$, $0.73$, $1.26$). Neither crossing coincides with the two-peak threshold, $R_c\simeq0.65$--$0.70$: for the light lens the doublet already fits better before the peaks split, and for the heavy lenses TA still fits better after. In Gaussian noise coloured by the O4 curve ($M_{Lz}=3\times10^5\,M_\odot$, $R=0.1$ and $0.3$, $100$ events, each with source-free fits), TA still reaches the higher maximum likelihood in $98$ and $78$ events at $\rho=20$ and in all at $\rho=50$, although the extra parameter of the doublet also fits part of the noise. At $\rho=10$ the doublet wins in $60$ and $73$ events, but with a fitted delay of $3.5$--$6\,\tau_c$ against a true $0.1$ or $0.3\,\tau_c$: its better fit does not describe the fold pair more faithfully. 

\begin{figure}[t]
    \centering
    \includegraphics[width=\columnwidth]{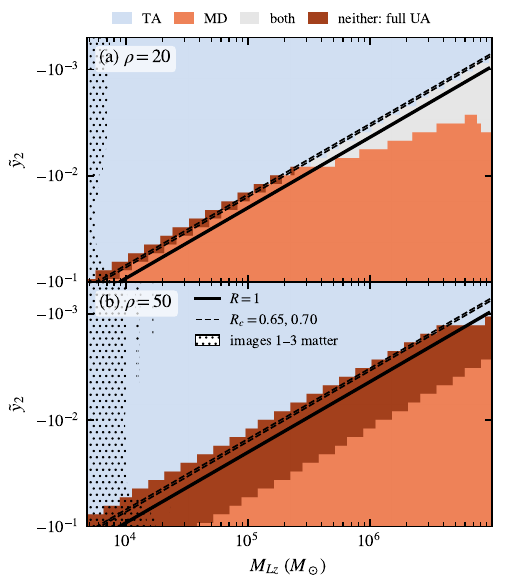}
    \caption{Which approximation is accurate at the physical parameters, $\|\delta h\|<1$, for a fold pair of $\rho=20$ (a) and $\rho=50$ (b): TA (blue), the Morse doublet (MD, orange), both (grey) or neither (red), where the full UA is needed. Hatched: images 1--3 may affect the comparison (Sec.~\ref{subsec:preference}). Dashed lines: $R_c=0.65$ and $0.70$; solid line: $R=1$. A model is accurate where $\rho<\rho_{\rm model}$, read on the right axes of Fig.~\ref{fig:R5}.}
    \label{fig:accuracy_maps}
\end{figure}

By the accuracy criterion, for an isolated fold pair of $\rho=20$ TA passes up to $R\approx0.4$--$0.7$ and the doublet from $R\approx0.7$--$1$, with a wide overlap at high lens mass; neither passes only in a narrow band around $R_c$ at $M_{Lz}\lesssim2.3\times10^5\,M_\odot$. For $\rho=50$ a band $R\approx0.4$--$4.4$ appears at every lens mass in which neither satisfies $\|\delta h\|<1$, and the full UA is needed [Fig.~\ref{fig:accuracy_maps}(b)]. The transition between merged and separated images is exactly where both simple approximations fail for loud events, which are rare among current detections. Table~\ref{tab:recipe} summarises where each approximation is accurate. It is stated for a given configuration, whose $R$ and lens mass are known only once a lensed model is fitted, so it does not select the model of an event before the analysis (Sec.~\ref{sec:discussion}).

The comparison so far treats the fold pair alone. We filter images 1--3 with the template of the fold pair and take their SNRs at the time where its SNR peaks. Their sum, divided by that peak SNR, bounds the fractional change of the peak irrespective of their phases. Where $\rho$ times this bound exceeds one, the scale of the accuracy criterion, images 1--3 may affect the comparison (hatched in Fig.~\ref{fig:accuracy_maps}). This happens only for $M_{Lz}\lesssim7\times10^3\,M_\odot$ at $\rho=20$ and $\lesssim1.7\times10^4\,M_\odot$ at $\rho=50$. Near these masses the bound crosses the threshold several times, following the sidelobes of the autocorrelation $C$.

\begin{table}[t]
    \centering
    \caption{Approximation accurate by the criterion $\|\delta h\|<1$ for a fold pair of given $R$, lens mass and optimal SNR $\rho$. These are the parameters of the configuration, not quantities known before a lensed fit.}
    \label{tab:recipe}
    \begin{tabular}{ll}
    \hline\hline
    Regime & Model \\ \hline
    $R\lesssim R_x(M_{Lz})$, $\rho<\rho_{\rm model}^{\rm TA}$ & TA, Eq.~\eqref{eq:TA_w} \\
    $R\gtrsim R_x$, $\rho<\rho_{\rm model}^{\rm MD}$ & Morse doublet \\
    neither passes & full UA \\
    \hline\hline
    \end{tabular}
\end{table}

\subsection{Signal consistency}
\label{subsec:chisq}

\begin{figure*}[t]
    \centering
    \includegraphics[width=\textwidth]{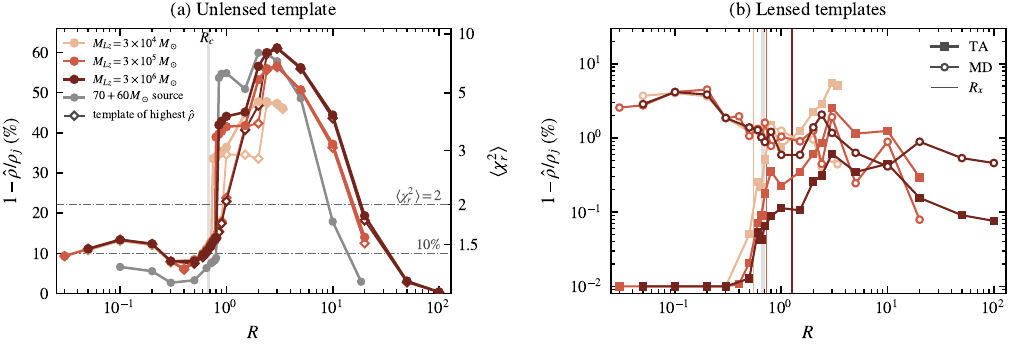}
    \caption{Loss of the reweighted SNR of each template, $1-\hat\rho/\rho_j$, for the noise-free fold pair, injected with the UA [Eq.~\eqref{eq:F_UA}] in both panels ($35+30\,M_\odot$, O4, power $\chi^2$ with $p=16$ bins), scaled so that the best-fitting unlensed template recovers $\rho_{\rm UL}=20$. (a) Unlensed template of highest SNR (circles) and of highest $\hat\rho$ (open diamonds); grey: $70+60\,M_\odot$ at $M_{Lz}=3\times10^5\,M_\odot$; right axis: the $\langle\chi^2_r\rangle$ that gives the loss; dash-dotted lines: $\langle\chi^2_r\rangle=2$ and a loss of $10\%$. (b) TA [Eq.~\eqref{eq:TA_w}] (filled squares) and MD [Eq.~\eqref{eq:F_doublet}] (open circles), with both lens and source parameters free; losses floored at $0.01\%$; thin vertical lines: $R_x=0.55$, $0.73$ and $1.26$ for the three lens masses. Colours: lens mass; shaded: $R_c$.}
    \label{fig:chisq}
\end{figure*}

Searches rank triggers not by $\rho$ but by an SNR reweighted with a signal-consistency test, which two-image interference can raise~\cite{chan-seo-25,chan-li26,wadekar26, roy26}. We apply the power $\chi^2$ of PyCBC~\cite{allen05,usman16} and its reweighted SNR,
\begin{equation}
    \begin{gathered}
    \chi^2=p\sum_{k=1}^{p}\Bigl|z_k-\frac{z}{p}\Bigr|^2,\\
    \langle\chi^2_r\rangle=1+\frac{\chi^2}{2p-2},\qquad
    \hat\rho=\rho_j\left[\frac{1+\langle\chi^2_r\rangle^3}{2}\right]^{-1/6},
    \end{gathered}
    \label{eq:chisq}
\end{equation}
where $z_k$ is the matched-filter output from the $k$-th of $p=16$ frequency bins of nearly equal template power, $z=\sum_kz_k$, $\rho_j$ is the SNR of template $j$ at the trigger (Eq.~\eqref{eq:snr}), and $\hat\rho=\rho_j$ for $\langle\chi^2_r\rangle\le1$~\cite{usman16,wadekar26}. We evaluate it at the sampled maximum of $|z|$ in the fold window, for the noise-free fold pair scaled so that the best-fitting unlensed template recovers $\rho_{\rm UL}=20$; the fold pair then has optimal SNR $\rho=\rho_{\rm UL}/\mathrm{FF}_{\rm UL}$. $\chi^2$ is then dominated by the excess due to the mismatch, and the $1$ in $\langle\chi^2_r\rangle$ is what Gaussian noise adds. Since the reweighting is nonlinear, $\hat\rho$ at this expected $\langle\chi^2_r\rangle$ is a deterministic proxy, not the mean of $\hat\rho$ over noise realizations. We quote the loss $1-\hat\rho/\rho_j$, the reduction of each template's own SNR. TA and the doublet recover up to $1.33\,\rho_{\rm UL}$, so their $\hat\rho$ can exceed $\rho_{\rm UL}$. The unlensed templates are continuous fits of the source parameters (Sec.~\ref{subsec:unlensed}) and, since a template that fits slightly worse can have a smaller $\chi^2$, we also give the largest $\hat\rho$ over the same family (open diamonds in Fig.~\ref{fig:chisq}).\footnote{For the reference doublet of Ref.~\cite{chan-li26} ($30+30\,M_\odot$, $\Delta t=30$\,ms, $\mu_{\rm rel}=0.8$, $\rho_j=30$) our implementation gives a noise-free excess $\langle\chi^2_r\rangle-1=14.0$ with an O3 design curve, against $\chi^2_r\simeq15$ quoted there for an O3 spectrum and $20$--$1024$\,Hz, and $12.5$ with our O4 curve.}

Searches also use a time-domain test, the autocorrelation $\xi^2$ of GstLAL~\cite{messick17}, which compares the SNR series around the trigger with the autocorrelation of the template within a window of tens of milliseconds, and which two-image interference raises as well~\cite{chan-seo-25,chan-li26}. We use the power $\chi^2$ because it is the test of the PyCBC pipeline on which our analysis is built, and because in the merged regime it follows from the fitting factor alone [Eq.~\eqref{eq:chisq_ff}]. The two tests see different parts of the residual. $\xi^2$ sees its shape in time near the peak, the distortion of $|z|$ that sets $R_c$, but nothing outside its window. The power $\chi^2$ sees its distribution in frequency, the fringes of $|F|^2$, which average out within the bins at long delays. Their dependence on the amplitude ratio is similar, but their dependence on the delay differs~\cite{chan-li26}, so the range of $R$ over which a fold pair is down-ranked can differ between the two tests. We do not evaluate $\xi^2$ here.

In the merged regime we find
\begin{equation}
    \langle\chi^2_r\rangle-1\simeq\frac{\rho^2\,(1-\mathrm{FF}^2)}{2p-2}
    \label{eq:chisq_ff}
\end{equation}
to within about $2\%$ for $R\le0.4$: the bins collect nearly all the power of the residual of the unlensed fit of Sec.~\ref{subsec:unlensed}, so its $1$--$2\%$ loss of SNR becomes $\langle\chi^2_r\rangle=1.25$--$1.55$ and a $6$--$13\%$ loss of $\hat\rho$ ($3$--$7\%$ for $70+60\,M_\odot$), Fig.~\ref{fig:chisq}. For a fixed signal shape and template, the excess grows as $\rho^2$, and the loss grows with it, from $1.5$--$3.5\%$ at $\rho_{\rm UL}=10$ to $30$--$47\%$ at $\rho_{\rm UL}=50$: a merged fold pair is mildly down-ranked at a typical SNR and strongly at a high one. Just above $R_c$ the best unlensed fit switches from the merged waveform to a single image and the other image becomes residual; the excess jumps to $\langle\chi^2_r\rangle>2$ at $R=0.75$--$0.85$ for both sources. The two fits differ there by less than $2\%$ in SNR, and the template that maximises $\hat\rho$ instead of $\rho$ keeps the merged one, whose residual the bins see only in part up to $R\simeq0.9$--$1$ (open diamonds). The damage peaks at $R\simeq2.4$--$3$ for the three lens masses and at $R\simeq2$ for $70+60\,M_\odot$, with a loss of $\hat\rho$ of $48$--$61\%$ that grows with $M_{Lz}$ as the images become more equal. It falls when the fringes of $|F|^2$, spaced by $1/\Delta t_f$, average out within the bins, and Eq.~\eqref{eq:chisq_ff} then overestimates the excess: $\langle\chi^2_r\rangle>2$ ends at $\Delta t_f\simeq85$--$100$\,ms for both sources ($R\simeq16$--$19$ for the two heavier lenses, $9.5$ for $70+60\,M_\odot$), and the loss exceeds $10\%$ up to $\Delta t_f\simeq0.1$--$0.18$\,s. For both sources, the onset is thus set by $R$, the end by the width of the bins, and the peak lies between them.

The source-free fits of TA and MD largely remove the excess. TA keeps the loss below $0.3\%$ for $R<R_c$ at every lens mass, and the Morse doublet below $2.1\%$ above $R_c$. Switching from TA to the doublet at $R_x$, the loss stays below $2.1\%$ over the whole range at $\rho_{\rm UL}=20$, against up to $61\%$ for the unlensed template. The doublet alone loses up to $4.5\%$ in the merged regime, and TA alone up to $5.5\%$ at large $R$ for the lightest lens, whose images are the least equal. In $\chi^2$ the doublet does better than TA only above $R_x$. At $3\times10^6\,M_\odot$, whose images are nearly equal, TA does as well as the doublet up to $R=100$, even though the doublet fits the waveform better above $R_x$. At $\rho_{\rm UL}=50$ (a fold pair of $\rho=50/\mathrm{FF}_{\rm UL}>50$) this switch still loses $9$--$13\%$ between $R_c$ and $R\simeq3$, in the band where neither approximation is accurate and Table~\ref{tab:recipe} calls for the full UA (Sec.~\ref{subsec:preference}). A free doublet, with free relative phase as well as delay and amplitude ratio, unlike the statistic of Ref.~\cite{wadekar26}, whose relative Morse phase takes only the four values $\ii^{\Delta n}$, $\Delta n=0,\dots,3$, also removes the excess (loss $\le1.3\%$), but in the merged regime it absorbs diffraction: it returns a relative phase of $(1.3$--$1.4)\,\pi/2$, $\mu_{\rm rel}\simeq1$ instead of the fold's $0.62$--$0.94$, and a delay $1.2$--$6.5$ times $\Delta t_f$. Its noise-free best fit approaches the fold's values to within $5\%$ only for $R\gtrsim2$. These are noise-free indicators for one detector and one noise curve, not detection efficiencies. For the lightest lenses images 1--3 must also be modelled, since at $3\times10^4\,M_\odot$ they raise the losses of TA and MD to up to $40\%$.

\section{Discussion and conclusions}
\label{sec:discussion}

We have introduced the ratio $R=\Delta t_f/\tau_c$ of the delay of the fold pair to the time resolution of the matched filter as the parameter that decides whether a matched-filter analysis sees the pair as a single, diffraction-shaped signal or as two images. Near a fold the delay, the magnifications and the Morse phase of the images are fixed by the lens, so this boundary can be predicted rather than mapped by injections. Three effects are ordered in $R$, but do not share one transition: the damage to the signal-consistency test, the splitting of the SNR series into two peaks, and the relative accuracy of TA and MD. We discuss them in the order in which a lensed event is analysed: the search that ranks it, the trigger it reports, and the interpretation of the candidate.

A fold pair reaches a matched-filter search as a single trigger, and a standard template bank recovers almost all of its SNR (Sec.~\ref{subsec:unlensed}). It is, however, down-ranked by the signal-consistency test, as other two-image signals are~\cite{chan-seo-25,chan-li26,wadekar26,roy26}. For the fold pair, $R$ sets where this happens. The loss of reweighted SNR sets in just above the two-peak threshold and is largest at a few times $\tau_c$ (Sec.~\ref{subsec:chisq}). Two-image statistics built from the unlensed SNR series~\cite{wadekar26,roy26} remove most of this loss.

The SNR series around the trigger still holds both images. Two peaks with relative phase $-\pi/2$ have been proposed as a signature of a highly magnified pair~\cite{lo-rico24}; for a fold pair they appear only above $R_c\simeq0.65$--$0.70$. This threshold is not the width of the autocorrelation, taken as the resolution in Refs.~\cite{lo-rico24,roy26}, but follows from the complex autocorrelation of the source, the Morse phase and the amplitude ratio of the images (Secs.~\ref{subsec:Rc_criterion} and~\ref{subsec:Rc_unequal}). The most magnified pairs, $R<R_c$, give a single distorted peak, so a single peak does not exclude a fold pair. Just above $R_c$ the peaks are displaced from the arrival times, so the delay and the amplitude ratio should be fitted rather than read off the peaks.

$R$ is not observed before a lensed model is fitted: it is derived from the fitted parameters. Our comparison of the models (Fig.~\ref{fig:accuracy_maps} and Table~\ref{tab:recipe}) is therefore a map of where each approximation is accurate, not a rule that selects the model of an event. Two shortcuts fail. The unlensed fit of a merged pair biases the source parameters beyond the statistical error for loud events (Sec.~\ref{subsec:unlensed}). A free doublet, as in Ref.~\cite{roy26}, restores the consistency test but absorbs the diffraction of the pair, and its lens parameters are correct only from $R\approx2$ (Sec.~\ref{subsec:chisq}). A restored consistency test therefore does not show that the fitted lens parameters are physical. A flexible two-image model may also absorb waveform systematics or non-Gaussian noise~\cite{roy26}.

A delay and a relative phase $\pi/2$ do not by themselves identify a fold, since a minimum and a saddle with this phase also arise near the caustics of other lenses, and the mechanism of the two-peak threshold applies to any such pair. Specific to the fold is the relation between amplitude ratio and delay, $1-\sqrt{\mu_{\rm rel}}\propto(\Delta t_f/t_M)^{1/3}$ (Sec.~\ref{subsec:TAerror}), the GW counterpart of the fold relations of quasar lenses~\cite{keeton05,congdon08}. Comparing the fitted relative magnification, delay and Morse phase with the relation of a point mass has been proposed as a test that an instrumental transient has no reason to pass~\cite{roy26}. The fold relation offers the same test for a fold, which we leave for future work.

The UA contains TA and MD as limits and has the same two lens parameters as MD, $\Delta t_f$ and $\mu_{\rm rel}$. As a closed-form function of frequency, it can replace the doublet in a two-image statistic or in parameter estimation at negligible cost. It is needed where neither limit is accurate for loud events, and where a free doublet returns biased lens parameters, $R\lesssim2$, which is also where the pair is most magnified. Built from the GO observables of the pair alone, it applies to the fold of any lens, but not near a cusp or for light lenses, whose other images also diffract.

Our results are for one source lensed by one equal-mass binary lens, with one detector at O4 sensitivity, aligned-spin waveforms and, except where stated, noise-free fits. For another source $R_c$ follows from its whitened spectrum (Sec.~\ref{subsec:Rc_criterion}). The crossover between TA and MD, however, has not been computed for other sources, lenses or sensitivities, and it changes along the caustic and near cusps~\cite{keeton05}. 
Future work will address the recovery of $R$ and $\mu_{\rm rel}$ by fits of the UA to full-wave signals in noise, a two-image statistic with the Morse phase and amplitude ratio of the fold imposed, detector networks and rates.

The same question arises in optics, where two coalescing fold images seen through a finite aperture are either separated or merged into Airy interference~\cite{berry07}, and for lensed fast radio bursts, searched for both as separate echoes~\cite{munoz16} and as a coherent copy of the voltage waveform within the burst~\cite{kader22,leung22}. The emission of a radio burst is not a known waveform, however, and scattering in the intervening plasma can destroy the coherence between the images. A compact binary, in contrast, emits a known chirp that keeps its coherence, so the interference between the images, including their Morse phase, enters the matched-filter output directly. For the fold pair the boundary then follows from first principles, as Sparrow's criterion for the complex autocorrelation of the source.

In summary, a single parameter, $R=\Delta t_f/\tau_c$, orders what a matched-filter analysis does with a fold pair. The SNR series splits into two peaks at $R_c\simeq0.65$--$0.70$, which we derive for any source from its whitened spectrum, the Morse phase and the amplitude ratio of the images. The accuracy of the approximations is set by the lens mass rather than by the peaks: TA is accurate for merged images and MD for separated ones, and for loud events ($\rho\gtrsim50$) neither is accurate for $R\approx0.4$--$4.4$. There, and wherever a free doublet would absorb the diffraction of the pair, the UA is needed; it has the same two parameters as MD and costs no more to evaluate.

\section*{Acknowledgements}
\label{Acknowledgements}
We are grateful to Juno C. L. Chan and Justin Janquart for helpful comments on the manuscript during the internal LVK review.
AMS acknowledges that this publication is part of the grant PREX2024-000258, linked to the Unit of Excellence María de Maeztu grant CEX2024-001451-M, both funded by MICIU/AEI/10.13039/501100011033. This research is also supported by grant PID2024-159689NB-C22, funded by MICIU/AEI/10.13039/501100011033 and by ERDF/EU, and by the Agència de Gestió d'Ajuts Universitaris i de Recerca (AGAUR), Generalitat de Catalunya (grant SGR-2025-01414). Computations were performed on the Nyx cluster of the Institut de Ci\`encies del Cosmos (ICCUB).

\appendix

\section{Validation against full-wave solutions}
\label{app:validation}

\begin{figure*}
    \centering
    \includegraphics[width=0.9\textwidth]{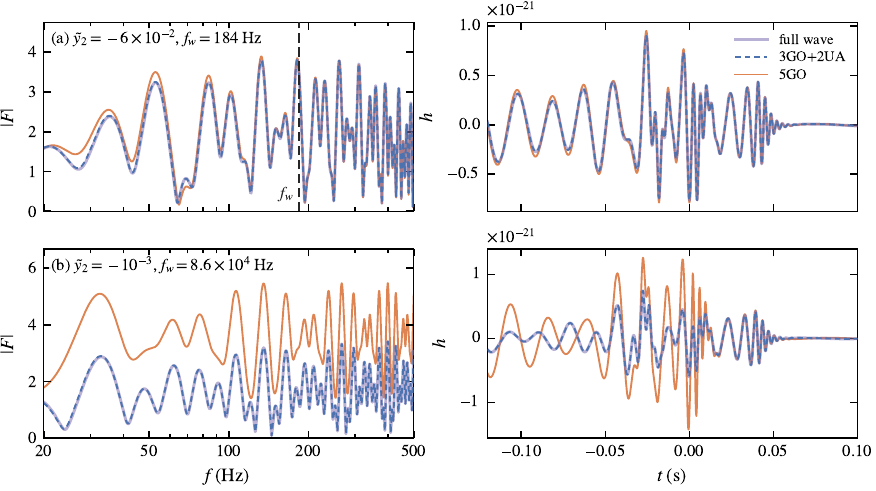}
    \caption{Transmission factor $|F|$ (left) and lensed waveform $h$ (right) for the binary lens with $M_{Lz}=5\times10^3\,M_\odot$ and the source of Sec.~\ref{sec:signals}: full-wave solution (\textsc{GWLens}, solid), the UA+GO construction of Eq.~\eqref{eq:F_BML} (3GO+2UA, dashed), and full GO of Eq.~\eqref{F_GO} (5GO). (a) $\tilde y_2=-6\times10^{-2}$, $f_w=184$\,Hz (dashed line); (b) $\tilde y_2=-10^{-3}$, $f_w\simeq9\times10^4$\,Hz. Time is measured from the merger of the signal arriving at the fold minimum M.}
    \label{fig2:full-wave}
\end{figure*}

We validate the construction of Eq.~\eqref{eq:F_BML} against a numerical full-wave solution obtained with \textsc{GWLens}~\cite{gwlens}. The two agree well (Fig.~\ref{fig2:full-wave}), with minor deviations at the low-frequency end of the band, where the condition $w|\Delta T|\gg1$ for the three isolated images begins to fail. We also compare with the full-GO solution of Eq.~\eqref{F_GO}, in which GO is applied to all images including the fold pair. In Fig.~\ref{fig2:full-wave}(a), $f_w=184\,\text{Hz}$, and the full-wave, UA+GO and full-GO solutions agree at $f\gtrsim f_w$. In Fig.~\ref{fig2:full-wave}(b), $f_w\simeq9\times10^4$\,Hz: the fold pair is affected by diffraction over the plotted range, and full GO deviates from the other two solutions, both in amplitude and in phase of the time-domain waveform.

\section{Time-domain waveforms}
\label{app:td_waveforms}

\begin{table}[b]
    \centering
    \caption{Lens parameters and characteristic timescales of the configurations of Fig.~\ref{fig3:td_waveforms}. $R=\Delta t_f/\tau_c$ is defined in Sec.~\ref{sec:resolvability}.}
    \label{tab:td_configurations}
    \begin{tabular}{cccccc}
    \hline\hline Panel & $M_{Lz}\,(M_\odot)$ & $\tilde{y}_2$ & $\Delta t_f$ (ms) & $f_w$ (Hz) & $R$ \\ \hline
    (a) & $3\times10^4$ & $-2.01\times10^{-2}$ & $1.57$ & $159$ & $0.30$ \\
    (b) & $3\times10^6$ & $-2.83\times10^{-4}$ & $0.26$ & $955$ & $0.05$ \\
    (c) & $3\times10^6$ & $-1.60\times10^{-3}$ & $3.51$ & $71$ & $0.67$ \\
    (d) & $3\times10^6$ & $-3.74\times10^{-3}$ & $12.6$ & $20$ & $2.40$ \\ \hline\hline
    \end{tabular}
\end{table}

\begin{figure}
    \centering
    \includegraphics[width=\columnwidth]{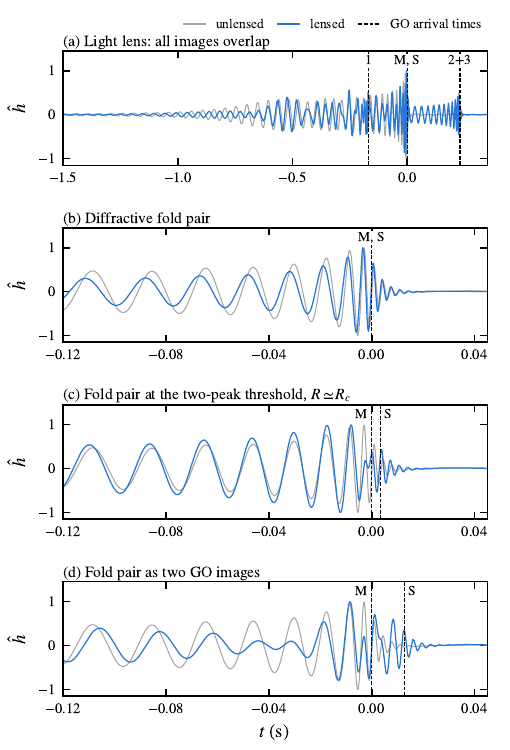}
    \caption{Lensed (blue) and unlensed (grey) time-domain waveforms, $\hat h=h/\max|h|$, each normalized to its maximum, for the configurations of Table~\ref{tab:td_configurations}, against the time $t$, measured from the GO arrival of the fold minimum M. Dashed lines: GO arrival times of the fold images M and S and of images 1 and 2+3. (a) Light lens: all images overlap and interfere. (b)--(d) Heavy lens, $M_{Lz}=3\times10^6\,M_\odot$, zoomed on the fold pair: (b) diffractive pair ($f_w\simeq1000$\,Hz, $R=0.05$); (c) pair at the two-peak threshold of Sec.~\ref{sec:resolvability} ($R=0.67$, $f_w\simeq70$\,Hz); (d) pair of GO images in the whole band ($f_w=20$\,Hz, $R=2.4$). Noise-free, high-passed at 20\,Hz.}
    \label{fig3:td_waveforms}
\end{figure}

Figure~\ref{fig3:td_waveforms} shows the waveforms for a source inside the caustic. For a light lens all images overlap and interfere over the last second of the signal (panel a). For a heavy lens the isolated images arrive far from the fold pair, and the pair goes from a single diffraction-shaped signal, whose phase and amplitude differ smoothly from the unlensed chirp (panel b, $f_w\simeq1000$\,Hz), through a pair whose two copies interfere near the merger (panel c, $f_w\simeq70$\,Hz), to two GO images separated by $12.6$\,ms (panel d, $f_w=20$\,Hz). Even in panel (d) the two copies overlap in the strain, because $\Delta t_f$ is much shorter than the signal; they appear as separate signals only when $\Delta t_f$ exceeds the signal duration, which for this source needs $|\tilde y_2|$ an order of magnitude larger. Whether a matched filter sees one image or two is a different question, decided at delays of a few milliseconds (Sec.~\ref{sec:resolvability}).

\section{Sidelobes of the autocorrelation}
\label{app:sidelobes}

The sidelobes of $|C(\tau)|$, Eq.~\eqref{eq:autocorr}, come from the edges of the whitened spectrum $W$, as those of a diffraction pattern come from the edges of the aperture. Integrating Eq.~\eqref{eq:autocorr} by parts, for $|\tau|\gtrsim\tau_c$
\begin{equation}
    C(\tau)\simeq\frac{W(f_b)\,e^{2\pi\ii f_b\tau}-W(f_a)\,e^{2\pi\ii f_a\tau}}{2\pi\ii\tau\int W\,df},
    \label{eq:C_edges}
\end{equation}
where $f_a$ and $f_b$ are the frequencies at which $W$ falls off steeply: the two edges interfere, and $|C|$ oscillates with period $1/(f_b-f_a)$ under a $1/\tau$ envelope. For a flat spectrum of width $B=f_b-f_a$ the result is exact, $|C|=|\sin(\pi B\tau)/(\pi B\tau)|$. Then $\tau_c=1.207/B$, and the sidelobes lie at $1.19$, $2.04$ and $2.88\,\tau_c$, with heights $0.217$, $0.128$ and $0.091$, whatever $B$.

The $70+60\,M_\odot$ source, dominated by its merger, is close to this case, with $B\simeq1.207/\tau_c\simeq130$\,Hz: its sidelobes are at $\pm1.16$, $\pm1.99$ and $\pm2.78\,\tau_c$, with heights $0.232$, $0.122$ and $0.066$, the outer ones lower because the edges of $W$ are not sharp. The $35+30\,M_\odot$ source has, besides a similar band at $60$--$300$\,Hz, an inspiral hump at $20$--$60$\,Hz that carries $38\%$ of $\int W\,df$. The band alone gives the same series of sidelobes, at $1.09$, $1.87$ and $2.66\,\tau_c$. The hump, narrow in frequency, adds a pedestal about $35$\,ms wide, which interferes with the first sidelobe, pulls it in to $\pm0.883\,\tau_c$ and raises it to $0.425$, and fills the dips between the others. In both cases the sidelobes depend on the source and the noise curve, not on the lens, and appear in the SNR series even when the fold pair is merged (Fig.~\ref{fig:three_panels}, $R=0.6$).

Counting every maximum of $|z|$ above half of its maximum therefore finds a third maximum at $2\%$ of the grid points of Fig.~\ref{fig:R1} for $35+30\,M_\odot$, whose first sidelobe is high, and at none for $70+60\,M_\odot$, whose sidelobes stay below $0.25$. Each lies on the sidelobe of a fold image, $0.66$--$0.92\,\tau_c$ from it, and the two-image model of Eq.~\eqref{eq:two_image_z} reproduces them. At the ten lightest lenses, the tail of image 1 adds to the sidelobe. They do not affect the fold-pair test of Sec.~\ref{subsec:Rc}, which uses the peak nearest each GO arrival time, and are the reason the onset of resolvability is calibrated by that test rather than by the number of maxima.

\section{Analytic two-peak threshold}
\label{app:Rc}

\begin{figure}
    \centering
    \includegraphics[width=\columnwidth]{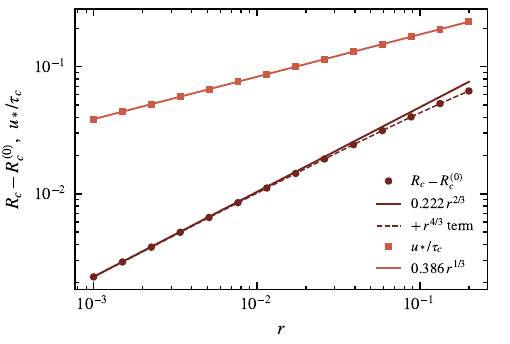}
    \caption{Shift of the threshold, $R_c-R_c^{(0)}$, and birth position of the second peak, $u_*$, against the asymmetry $r$ ($35+30\,M_\odot$, two-image model, noise-free): exact (points) and Eq.~\eqref{eq:Rc_cusp} with $K$ and $k$ computed from $C$ (solid); dashed: with the next term, $\propto r^{4/3}$.}
    \label{fig:Rc_cusp_law}
\end{figure}

The forms of the envelope $\ell$ and the phase $\varphi$ of $C(\tau)$, given by Eq.~\eqref{eq:C_modphase}, follow from the cumulants $\kappa_n$ of the normalized spectrum $W/\!\int W\,df$, whose characteristic function is $C$:
\begin{equation}
    \ln C=\sum_{n\ge1}\frac{\kappa_n}{n!}(2\pi\ii\tau)^n .
    \label{eq:lnC_cumulants}
\end{equation}
The even cumulants give the envelope and the odd ones the phase,
\begin{equation}
\begin{split}
    \ell&=-2\pi^2\sigma_f^2\tau^2+\frac{(2\pi)^4}{24}\kappa_4\tau^4-\dots,\\
    \varphi&=2\pi\bar f\tau-\frac{(2\pi)^3}{6}\kappa_3\tau^3+\dots,
\end{split}
    \label{eq:ell_phi_series}
\end{equation}
with $\bar f=\kappa_1$ and $\sigma_f^2=\kappa_2$. The curvature of the phase, $\varphi''\simeq-(2\pi)^3\kappa_3\tau$, is set by the third cumulant, i.e.\ by the skewness $\kappa_3/\sigma_f^3$ of $W$, which the chirp makes nonzero.

We now turn to the two images. In Eq.~\eqref{eq:two_image_z} time is measured from the arrival of the minimum; here we measure it from the midpoint between the two images, $u=t-t_0$, where $t_0=\Delta t_f/2$ is half the delay between them, and times are in units of $\tau_c$. The minimum and the saddle then peak at $u=-t_0$ and $u=+t_0$, and Eq.~\eqref{eq:two_image_z} reads $z\propto C(t_0+u)+\ii\sqrt{\mu_{\rm rel}}\,C(u-t_0)$. With $\ell_\pm=\ell(t_0\pm u)$ and $\varphi_\pm=\varphi(t_0\pm u)$, the first term is $C(t_0+u)=e^{\ell_++\ii\varphi_+}$, and, since $C(-\tau)=C(\tau)^*$, the second is $C(u-t_0)=C(t_0-u)^*=e^{\ell_--\ii\varphi_-}$. The power $P=|z|^2$ of Eq.~\eqref{eq:quadrature} is then
\begin{equation}
\begin{split}
    P(u)={}&e^{2\ell_+}+\mu_{\rm rel}\,e^{2\ell_-}\\
    &+2\sqrt{\mu_{\rm rel}}\;e^{\ell_++\ell_-}\sin(\varphi_++\varphi_-).
\end{split}
\label{eq:P_env}
\end{equation}
The first two terms are the two images and the last one is their interference; the images enter as complex conjugates, so their phases add. For a relative Morse index $\Delta n$ the sine becomes $\cos(\varphi_++\varphi_--\Delta n\,\pi/2)$. At the midpoint, $u=0$, $\ell_\pm=\ell(t_0)$ and $\varphi_\pm=\varphi(t_0)$ for any $\mu_{\rm rel}$: the two images contribute the same $|C(t_0)|$, with phases $\pm\varphi(t_0)$, and differ only in their weights, $1$ and $\sqrt{\mu_{\rm rel}}$. Hence $P(0)=|C|^2\big[1+\mu_{\rm rel}+2\sqrt{\mu_{\rm rel}}\sin2\varphi\big]$, and for equal images, $\mu_{\rm rel}=1$,
\begin{equation}
    P(0)=2|C|^2(1+\sin2\varphi),
    \label{eq:P0_equal}
\end{equation}
with $C$ and $\varphi$ evaluated at $t_0$.

For the case of equal images, $\mu_{\rm rel}=1$, $P$ is even in $u$, and the second peak appears when $P''(0)$ changes sign. Differentiating Eq.~\eqref{eq:P_env} twice at $u=0$, the two image terms give $4(\ell''+2\ell'^2)e^{2\ell}$. In the interference term the exponent $\ell_++\ell_-$ and the phase $\varphi_++\varphi_-$ are even in $u$, with second derivatives $2\ell''$ and $2\varphi''$, and they give $4(\ell''\sin2\varphi+\varphi''\cos2\varphi)e^{2\ell}$. Together,
\begin{equation}
    P''(0)=4\,e^{2\ell}\big[(1+\sin2\varphi)\,\ell''+2\ell'^2+\varphi''\cos2\varphi\big]_{t_0},
    \label{eq:P2_local}
\end{equation}
and $P''(0)=0$ is Eq.~\eqref{eq:Rc_local}. For a Gaussian envelope and a linear phase it gives the closed form of Eq.~\eqref{eq:Rc_gauss}.

For equal images the same criterion also follows in the frequency domain. There it needs neither $C$ nor its unwrapped phase and their derivatives, which are noisy where $|C|$ is small, but only three moments of the whitened spectrum, which a search already has; this is the practical form of the criterion, Eq.~\eqref{eq:Rc_freq}. Here times are in physical units. Inserting Eq.~\eqref{eq:autocorr}, with $W$ normalized, $\int W\,df=1$, into Eq.~\eqref{eq:two_image_z} gives $z(u)=\int W(f)\,e^{2\pi\ii fu}\big(e^{\ii\theta}+\ii e^{-\ii\theta}\big)df$, with $\theta=2\pi ft_0=\pi f\Delta t_f$. Since $e^{\ii\theta}+\ii e^{-\ii\theta}=2e^{\ii\pi/4}\cos(\theta-\pi/4)$,
\begin{equation}
    z(u)=2e^{\ii\pi/4}\int W(f)\cos\!\left(\pi f\Delta t_f-\tfrac\pi4\right)e^{2\pi\ii fu}\,df ,
    \label{eq:z_freq}
\end{equation}
the Fourier transform of the lensed spectrum $W\cos(\pi f\Delta t_f-\pi/4)$, up to the constant phase $e^{\ii\pi/4}$. Its derivatives at the midpoint are $z^{(k)}(0)=2e^{\ii\pi/4}(2\pi\ii)^kM_k$, with the moments $M_k$ of Eq.~\eqref{eq:Rc_freq}. They share the phase $e^{\ii\pi/4}$, which drops out of $P=|z|^2$: $P'(0)=2\,\mathrm{Re}(z'z^*)=0$, as it must for equal images, and
\begin{equation}
    P''(0)=2\,\mathrm{Re}(z''z^*)+2|z'|^2=32\pi^2\left(M_1^2-M_0M_2\right),
    \label{eq:P2_freq}
\end{equation}
i.e.\ $P''(0)=-32\pi^2M_0^2\,[M_2/M_0-(M_1/M_0)^2]$, minus the frequency variance of the lensed spectrum. It vanishes when Eq.~\eqref{eq:Rc_freq} holds. Equation~\eqref{eq:P2_freq} is Eq.~\eqref{eq:P2_local} written in frequency, with no approximation. For a relative Morse index $\Delta n$, $\ii\to\ii^{\Delta n}$ and $\pi/4\to\Delta n\,\pi/4$.

For unequal images, $\mu_{\rm rel}<1$, the symmetry $u\to-u$ is lost, and the second peak is no longer born at the midpoint. Near the tip of the cusp, $R\simeq R_c^{(0)}$ and $r\to0$, it is born at small $u$, and we expand $P$ to fourth order,
\begin{equation}
    P(u)\simeq P_0-\gamma\,u+\tfrac12P_2\,u^2+\tfrac1{24}P_4\,u^4 .
    \label{eq:P_quartic}
\end{equation}
The even coefficients are those of equal images: the curvature changes sign at $R_c^{(0)}$, and the quartic term keeps the peaks bounded,
\begin{equation}
    P_2\simeq b_1\big(R-R_c^{(0)}\big),\quad b_1>0;\qquad \alpha\equiv-P_4/6>0 .
    \label{eq:P2_b1}
\end{equation}
The odd coefficients vanish for equal images and are of order $r$. The linear one, $\gamma$, tilts $P$ and decides where the second peak appears; the cubic one changes the result only at the next order and is dropped. With $\mu_{\rm rel}=(1-r)^2/(1+r)^2\simeq1-4r$, the interference term of Eq.~\eqref{eq:P_env} stays even in $u$, and the asymmetry enters only through the weight of the saddle term, $\mu_{\rm rel}e^{2\ell_-}$. Then $\gamma=-P'(0)$ gives
\begin{equation}
    \gamma=8r\,|\ell'(t_0)|\,|C(t_0)|^2,
    \label{eq:gamma_tilt}
\end{equation}
so the more magnified minimum pulls the main peak to its side, $u<0$. With $V=-P$, whose minima are the peaks of $P$, Eq.~\eqref{eq:P_quartic} is the normal form of the cusp~\cite{berry80iv},
\begin{equation}
    V\propto\frac{u^4}{4}+\frac{\zeta_2 u^2}{2}+\zeta_1 u,\qquad V'=u^3+\zeta_2 u+\zeta_1 ,
 \label{eq:cusp_normal}
\end{equation}
with $\zeta_2=-P_2/\alpha$ and $\zeta_1=\gamma/\alpha$, after dividing by $\alpha$ and dropping the constant. $\alpha>0$ makes the pitchfork supercritical, the two peaks appearing for $R>R_c^{(0)}$. $V'=0$ has three real roots, i.e.\ two peaks of $P$ and the dip between them, for $4\zeta_2^3+27\zeta_1^2<0$. On the boundary the new maximum and the dip are born together at a saddle-node point, $V'=V''=0$, at $u_*=(\zeta_1/2)^{1/3}>0$, on the side of the saddle. With $\zeta_2$ and $\zeta_1$ from Eqs.~\eqref{eq:P2_b1} and~\eqref{eq:gamma_tilt}, the boundary gives $R_c-R_c^{(0)}=(3/b_1)(\alpha\gamma^2/4)^{1/3}$ and this $u_*$, i.e.\ Eq.~\eqref{eq:Rc_cusp} with
\begin{equation}
\begin{split}
    K&=\frac{3}{b_1}\,\alpha^{1/3}\left(4|\ell'|\,|C|^2\right)^{2/3},\\
    k&=\left(\frac{4|\ell'|\,|C|^2}{\alpha}\right)^{1/3},
\end{split}
    \label{eq:K_k}
\end{equation}
evaluated at $t_0=R_c^{(0)}/2$. For $35+30\,M_\odot$, $b_1=143.9$, $\alpha=71.6$ and $8|\ell'||C|^2=8.23$; for $70+60\,M_\odot$, $120.1$, $30.7$ and $8.14$. Exchanging the images and reversing time maps $r\to-r$ and $u\to-u$ and leaves the number of peaks unchanged, so the even coefficients are even in $r$ and the odd ones odd. The corrections to Eq.~\eqref{eq:Rc_cusp} are therefore relative powers of $r^{2/3}$, the first $\propto r^{4/3}$ (coefficient $-0.100$ for $35+30\,M_\odot$, fitted).

\bibliography{fold-caustic}

\end{document}